\ifdefined\pdfoutput\pdfoutput=1\fi
\documentclass[aps,prl,reprint,amsmath,amssymb,superscriptaddress,nofootinbib,preprintnumbers,floatfix]{revtex4-2}
\usepackage[T1]{fontenc}
\usepackage{lmodern,microtype,graphicx,booktabs,tikz}
\usepackage{hyperref,needspace}
\usetikzlibrary{arrows.meta,decorations.markings}
\definecolor{blueink}{HTML}{124B74}
\definecolor{clay}{HTML}{A24221}

\hypersetup{pdfencoding=auto,colorlinks=true,linkcolor=blueink,urlcolor=blueink,citecolor=blueink,
pdftitle={Higher-Spin Holography from n-gon Triangulation},pdfauthor={Yu-tin Huang, Chia-Kai Kuo, Yohan Liu, Jiajie Mei}}
\newcommand{\dd}{\mathrm{d}}
\newcommand{\ii}{\mathrm{i}}
\newcommand{\Res}{\operatorname{Res}}

\newcommand{\OG}{\operatorname{OG}}
\newcommand{\GL}{\mathrm{GL}}

\newcommand{\bk}{\mathbf k}
\newcommand{\bP}{\mathbf P}

\newcommand{\minor}[2]{(#1\!\mid\!#2)}
\newcommand{\la}{\lambda}
\newcommand{\bla}{\tilde\lambda}

\newcommand{\vp}{\varphi}
\newcommand{\cT}{\mathcal T}
\newcommand{\arxiv}[1]{\href{https://arxiv.org/abs/#1}{arXiv:#1}}

\ExplSyntaxOn

\clist_new:N \g_hs_citations_clist
\cs_new_eq:NN \hs_saved_citation:n 
\cs_set_protected:Npn  #1
  {
    \hs_saved_citation:n {#1}
    \clist_gput_right:Nn \g_hs_citations_clist {#1}
  }

\seq_new:N \l_hs_entries_seq
\prop_new:N \l_hs_entries_prop
\clist_new:N \l_hs_keys_clist

\NewDocumentEnvironment{orderedreferences}{m +b}
  {
    \clist_set_eq:NN \l_hs_keys_clist \g_hs_citations_clist
    \seq_set_split:Nnn \l_hs_entries_seq {\bibitem} {#2}
    \seq_pop_left:NN \l_hs_entries_seq \l_tmpa_tl
    \seq_map_inline:Nn \l_hs_entries_seq
      {
        \tl_set:Nx \l_tmpa_tl { \tl_head:n {##1} }
        \prop_if_in:NVT \l_hs_entries_prop \l_tmpa_tl
          {
            \PackageError{orderedreferences}
              {Duplicate~bibliography~key~\l_tmpa_tl}
              {Give~each~bibitem~a~unique~key.}
          }
        \prop_put:NVn \l_hs_entries_prop \l_tmpa_tl
          { \bibitem ##1 }
        \clist_put_right:NV \l_hs_keys_clist \l_tmpa_tl
      }
    \clist_remove_duplicates:N \l_hs_keys_clist
    
  }{}

\ExplSyntaxOff

\begin{document}
\preprint{MPP-2026-201}
\title{Higher-Spin Holography from \texorpdfstring{$n$}{n}-gon Triangulation}
\author{Yu-tin Huang}
\affiliation{Department of Physics and Center for Theoretical Physics, National Taiwan University, Taipei 10617, Taiwan}
\affiliation{Physics Division, National Center for Theoretical Sciences, Taipei 10617, Taiwan}
\affiliation{Max Planck--IAS--NTU Center for Particle Physics, Cosmology and Geometry, Taipei 10617, Taiwan}
\author{Chia-Kai Kuo}
\affiliation{Max-Planck-Institut f\"ur Physik, Werner-Heisenberg-Institut, D-85748 Garching bei M\"unchen, Germany}
\author{Yohan Liu}
\affiliation{Department of Physics and Center for Theoretical Physics, National Taiwan University, Taipei 10617, Taiwan}
\author{Jiajie Mei}
\affiliation{Institute of Physics, University of Amsterdam, Amsterdam, 1098 XH, The Netherlands}
\begin{abstract}
In this Letter, we study the momentum-space correlators
of the scalar singlet in the three-dimensional free $O(N)$ vector model.
We express these correlators as sums of scalar triangles whose
coefficients make the cosmological triple cutting rule manifest,
rendering the correlators \emph{triple-cut constructible}.
Consistency with single cuts uniquely fixes the higher-spin exchange
kernel to be precisely that required by the spin-four Ward identity,
thereby providing an on-shell avatar of higher-spin symmetry.
For arbitrary $n$, a recursion at fixed cyclic order expands each polygon
in cubic trees dual to its triangulations. Summing over orders projects
the exchange on every internal edge onto even spins. A single orthogonal
Grassmannian integral for each order makes conformal symmetry manifest
and generates all planar cubic trees as residues of the same integrand.
\end{abstract}
\maketitle
\raggedbottom

\section*{I. Introduction}

Higher-spin holography relates the exchange of an infinite
tower of bulk fields to a simple class of boundary loop
integrals. In the proposed duality between minimal higher-spin
gravity in $\mathrm{AdS}_4$ and the singlet sector of the
three-dimensional free $O(N)$ vector model~\cite{KP,Vasiliev,GY},
the bulk contains a scalar and one massless gauge field of
each even spin $J\geq2$~\cite{FF}. Wick contractions express
the connected momentum-space correlators of the scalar
bilinear as sums of one-loop polygons~\cite{DLcorr}.

In position space, three-point functions computed directly
from Vasiliev's equations agree with those of the free
vector model~\cite{GY,GY2,DV}. Higher-spin symmetry fixes
the correlators of conserved currents~\cite{MZ}. Bulk
higher-spin invariants reproduce these correlators at two
and three points~\cite{CS} and at arbitrary
multiplicity~\cite{DS,BBFS}. A related twistor construction
yields the generating functional of the free $U(N)$
model~\cite{NeimanTwistor}. Conversely, matching boundary
correlators to Witten diagrams has led to the reconstruction
of the full set of cubic couplings~\cite{ST} and the quartic
scalar interaction~\cite{BEPS}.

In this Letter, we study momentum-space correlators and
explore the underlying bulk dynamics through cosmological
cutting rules~\cite{Meltzer,GJP,MP,GJLP}. We first observe
that a special feature of the theory emerges already at the
level of integral reduction, where only one-loop scalar
triangles appear. The resulting representation makes the
triple-cut rules manifest and is reminiscent of the
no-triangle property of one-loop $\mathcal{N}=4$ SYM and
$\mathcal{N}=8$ supergravity in four dimensions. As a
consequence, the correlators are
\emph{triple-cut constructible}. Furthermore, we demonstrate
that consistency between triple-cut constructibility and
single-cut factorization, together with Euclidean regularity,
uniquely fixes the infinite higher-spin exchange kernel,
providing an on-shell realization of the higher-spin
symmetry of the theory.

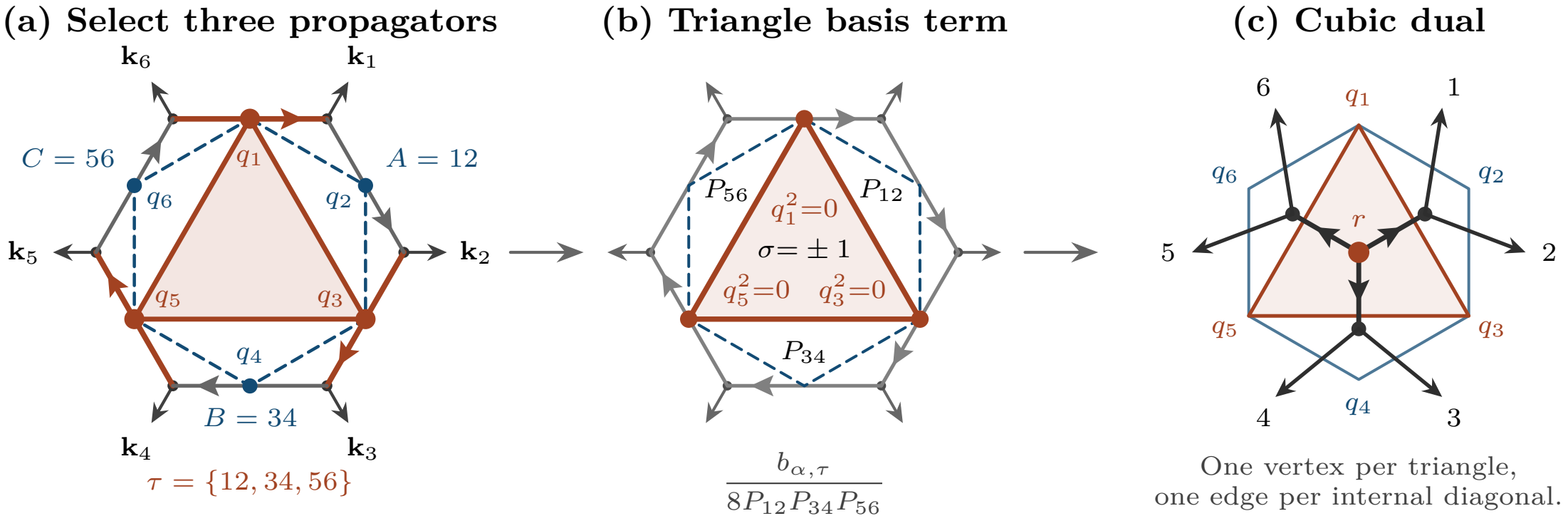
\begin{figure*}[t]
\centering
\begin{tikzpicture}[x=1cm,y=1cm,line cap=round,line join=round,
 every node/.style={font=\scriptsize},
 internal flow/.style={postaction={decorate},decoration={markings,
   mark=at position #1 with {\arrow{Stealth[length=6pt,width=5.45pt,inset=1.1pt]}}}},
 outgoing/.style={-{Stealth[length=5.2pt,width=4.5pt]}}]
 \begin{scope}[shift={(-5.15,0)}]
  \node[font=\small\bfseries] at (0,2.13) {(a) Select three propagators};
  \foreach \i/\ang in {1/60,2/0,3/-60,4/-120,5/180,6/120}{
    \coordinate (av\i) at (\ang:1.43);
    \draw[black!75,line width=.80pt,outgoing] (av\i)--(\ang:1.83);
    \fill[black!80] (av\i) circle (1.45pt);
    \node at (\ang:2.10) {$\bk_{\i}$};
  }
  \foreach \i/\j in {6/1,2/3,4/5}
    \draw[clay,line width=1.45pt,internal flow=.85] (av\i)--(av\j);
  \foreach \i/\j in {1/2,3/4,5/6}
    \draw[black!60,line width=1pt,internal flow=.85] (av\i)--(av\j);
  \foreach \j/\ang in {0/90,1/30,2/-30,3/-90,4/-150,5/150}{
    \coordinate (a\j) at (\ang:1.24);
  }
  \draw[blueink,densely dashed,line width=.85pt]
     (a0)--(a1)--(a2)--(a3)--(a4)--(a5)--cycle;
  \fill[clay!13] (a0)--(a2)--(a4)--cycle;
  \draw[clay,line width=1.3pt] (a0)--(a2)--(a4)--cycle;
  \foreach \j/\ang/\leg in {0/90/1,2/-30/3,4/-150/5}{
    \fill[clay] (a\j) circle (2.65pt);
    \node[clay,inner sep=0pt] at (\ang:.87) {$q_{\leg}$};
  }
  \foreach \j/\ang/\leg in {1/30/2,3/-90/4,5/150/6}{
    \fill[blueink] (a\j) circle (2.0pt);
    \node[blueink,inner sep=0pt] at (\ang:.96) {$q_{\leg}$};
  }
  \node[blueink] at (1.69,.88) {$A=12$};
  \node[blueink] at (0,-1.53) {$B=34$};
  \node[blueink] at (-1.69,.88) {$C=56$};
  \node[clay,inner sep=0pt] at (0,-2.14) {$\tau=\{12,34,56\}$};
 \end{scope}
 \draw[-{Stealth[length=2.5mm]},line width=.8pt,black!60] (-2.73,0)--(-2.05,0);
 \begin{scope}[shift={(0,0)}]
  \node[font=\small\bfseries] at (0,2.13) {(b) Triangle basis term};
  \foreach \i/\ang in {1/60,2/0,3/-60,4/-120,5/180,6/120}{
    \coordinate (bv\i) at (\ang:1.43);
    \draw[black!60,line width=.75pt,outgoing] (bv\i)--(\ang:1.83);
    \fill[black!70] (bv\i) circle (1.25pt);
  }
  \foreach \i/\j in {6/1,1/2,2/3,3/4,4/5,5/6}
    \draw[black!50,line width=.95pt,internal flow=.85] (bv\i)--(bv\j);
  \foreach \j/\ang in {0/90,1/30,2/-30,3/-90,4/-150,5/150}{
    \coordinate (b\j) at (\ang:1.24);
  }
  \draw[blueink,densely dashed,line width=.75pt] (b0)--(b1)--(b2)--(b3)--(b4)--(b5)--cycle;
  \fill[clay!10] (b0)--(b2)--(b4)--cycle;
  \draw[clay,line width=1.4pt] (b0)--(b2)--(b4)--cycle;
  \foreach \s/\ang in {0/90,2/-30,4/-150}{
     \fill[clay] (b\s) circle(2.3pt);
  }
  \node[clay,inner sep=0pt] at (0,.404) {$q_1^2{=}0$};
  \node[clay,inner sep=0pt] at (.445,-.35) {$q_3^2{=}0$};
  \node[clay,inner sep=0pt] at (-.445,-.35) {$q_5^2{=}0$};
  \node at (.72,.575) {$P_{12}$};
  \node at (0,-.925) {$P_{34}$};
  \node at (-.72,.575) {$P_{56}$};
  \node[inner sep=0pt] at (0,.02) {$\sigma{=}\pm 1$};
  \node[text=black!75] at (0,-2.14) {$\displaystyle \frac{b_{\alpha,\tau}}{8P_{12}P_{34}P_{56}}$};
 \end{scope}
 \draw[-{Stealth[length=2.5mm]},line width=.8pt,black!60] (2.05,0)--(2.73,0);
 \begin{scope}[shift={(5.15,0)}]
  \node[font=\small\bfseries] at (0,2.13) {(c) Cubic dual};
  \foreach \j/\ang in {0/90,1/30,2/-30,3/-90,4/-150,5/150}{
    \coordinate (c\j) at (\ang:1.18);
  }
  \draw[blueink!75,line width=.75pt] (c0)--(c1)--(c2)--(c3)--(c4)--(c5)--cycle;
  \fill[clay!9] (c0)--(c2)--(c4)--cycle;
  \draw[clay,line width=.95pt] (c0)--(c2)--(c4)--cycle;
  \foreach \ang/\i/\j/\s in {30/1/2/A,-90/3/4/B,150/5/6/C}{
    \coordinate (u\s) at (\ang:.71);
    \draw[black!82,line width=1.30pt,internal flow=.66] (0,0)--(u\s);
    \fill[black!80] (u\s) circle(1.95pt);
    \draw[black!82,line width=1.0pt,outgoing] (u\s)--({\ang+30}:1.55);
    \draw[black!82,line width=1.0pt,outgoing] (u\s)--({\ang-30}:1.55);
    \node at ({\ang+30}:1.77) {$\i$};
    \node at ({\ang-30}:1.77) {$\j$};
  }
  \foreach \ang/\leg in {90/1,-30/3,-150/5}
    \node[clay,inner sep=0pt] at (\ang:1.43) {$q_{\leg}$};
  \foreach \ang/\leg in {30/2,-90/4,150/6}
    \node[blueink,inner sep=0pt] at (\ang:1.43) {$q_{\leg}$};
  \fill[clay] (0,0) circle(2.8pt);
  \node[clay,inner sep=1pt] at (0,.29) {$r$};
  \node[text=black!75,align=center] at (0,-2.14)
    {One vertex per triangle,\\one edge per internal diagonal.};
 \end{scope}
\end{tikzpicture}
\caption{From the ordered hexagon $(123456)$ to a cubic tree.
(a) The $q_i$ flow clockwise and the $\bk_i$ point outward.
The cut momenta $q_A=q_1$, $q_B=q_3$, $q_C=q_5$ enter arcs $12,34,56$, respectively.
(b) The three cuts fix two translations of the hexagon.
The triangle has side lengths $P_{12},P_{34},P_{56}$.
(c) The initial triangle is dual to $r$, from which $\bP_X$ flows to the vertex of arc $X$.}
\label{fig:star}
\end{figure*}

At fixed cyclic order, the kernel enters a recursion for
the triangle coefficients. Each residue attaches a triangle
along a diagonal of the dual $n$-gon (Fig.~\ref{fig:star}).
Iterating the recursion generates all its triangulations.
Summing over cyclic orders projects each internal edge of
the dual cubic tree onto the even-spin tower. This echoes 
Neiman's position-space cubic construction involving higher-spin
fields and Didenko--Vasiliev particles~\cite{Neiman}.

The orthogonal Grassmannian makes the conformal Ward
identities manifest~\cite{CG,BD}. De and Lee used it to
describe four-point higher-spin exchange in a related
model~\cite{DLgrass}. Similar residues describe cuts of
gluon wavefunctions~\cite{NPRST}. Here we show that a single
Grassmannian integrand unifies all planar cubic trees at
fixed cyclic order. 

\section*{II. From boundary polygons to cubic trees}

Let $C_n$ denote the connected correlator of
$\mathcal O=\tfrac12:\!\vp^a\vp^a\!:$, stripped of the
momentum delta function and a factor of $N$. For $n\ge3$,
Wick contractions give one polygon $I_n^\alpha$ for each permutation $\alpha\in S_n$ of the legs,
modulo the dihedral group $\mathrm{Dih}_n$ of cyclic rotations and reversals. Within a given order, number
the legs $1,\ldots,n$ consecutively and let $q_i$ enter leg $i$.
Then
\begin{equation}
 \begin{aligned}
 C_n&\equiv\frac1N\langle\mathcal O(\bk_1)\cdots
 \mathcal O(\bk_n)\rangle'_c
 =\sum_{\alpha\in S_n/\mathrm{Dih}_n} I_n^\alpha,\\
 I_n^\alpha&=\int\frac{\dd^3q_1}{(2\pi)^3}
 \prod_{i=1}^n\frac1{q_i^2},\qquad
 \bk_i=q_i-q_{i+1}.
 \end{aligned}
 \label{polygon}
\end{equation}
Here $q_{n+1}=q_1$. It is useful to regard the $q_i$ as the vertices of the dual polygon, whose edges are the external momenta [Fig.~\ref{fig:star}(a)].

In three dimensions scalar polygons reduce entirely to
triangles~\cite{Melrose,Petersson,Schnetz}. Each triangle
partitions the order into three consecutive arcs
$\tau=\{A,B,C\}$. The total momenta inflow for each arc will be denoted as,
\[
 \bP_X=\sum_{a\in X}\bk_a=q_i-q_j,\qquad
 P_X=|\bP_X|,\quad k_i=|\bk_i|.
\]
The triangle integral integrates to $\frac{1}{8P_AP_BP_C}$, and thus the scalar polygon can be expressed as, 
\begin{equation}
 I_n^\alpha=\sum_\tau b_{\alpha,\tau}\times\frac{1}{8P_AP_BP_C}.
 \label{orderedreduction}
\end{equation}
The integral coefficient $b_{\alpha,\tau}$ for each triangle can be nicely captured by Cayley determinant formula~\cite{Melrose}, which expresses it as a rational function of $(q_i-q_j)^2$.

Equivalently, we can compute these coefficients by generalized
unitarity. Putting the three propagators on shell,
$q_A^2=q_B^2=q_C^2=0$, fixes the loop momentum to two complex
solutions $\sigma=\pm$. Let $q_{X,\sigma}$ enter arc
$X=(i_1,\ldots,i_m)$ on solution $\sigma$, with the legs
ordered as in $\alpha$. The uncut propagators factorize into
three ordered arc functions,
\begin{equation}
 \begin{aligned}
 b_{\alpha,\tau}
 &=\frac12\sum_{\sigma=\pm}\prod_{X\in\tau}
    \Pi^\alpha_X(q_{X,\sigma}),\\
 \Pi^\alpha_X(q)
 &=\prod_{j=1}^{m-1}\frac{1}{(q-\sum_{r=1}^j\bk_{i_r})^2}.
 \end{aligned}
 \label{triplecut}
\end{equation}
Note that if $X$ does not appear as a subset in the ordering $\alpha$, $\Pi^\alpha_X=0$, while $\Pi^\alpha_{k_i}=1$.

Each polygon is thus a sum of arc functions times
triangle integrals. Summing over $\alpha$, we obtain
\begin{equation}
 \boxed{\displaystyle C_n=\sum_{\tau=\{A,B,C\}}\frac{1}{16P_AP_BP_C}
 \sum_{\sigma=\pm}\prod_{X\in\tau}\Pi_X(q_{X,\sigma})\,,}
 \label{eq:TripleCutRep}
\end{equation}
with
$\Pi_X(q)=
\sum_{\alpha_X}
\Pi_X^{\alpha_X}(q)$, where $\alpha_X$ runs over the permutations of the legs of $X$.

\subsection*{A. Cosmological cutting rules}
Remarkably the representation in \eqref{eq:TripleCutRep} \textit{manifests} the triple-cut cutting rule. That is, the interacting bulk theory emerges by reorganizing the boundary correlator in this form.

\emph{Single-cut.---}
Cutting rules express discontinuities under
energy flips as products of lower-point discontinuities
sewn together by summing over intermediate on-shell
states~\cite{Meltzer,GJP,MP,GJLP}. Here we first show how the single-cut is satisfied, though not manifest, by the boundary correlator.

On the integrated correlator we define the discontinuity in $P$,
\begin{equation}
\Delta_P f\equiv f(P)-f(-P)
\end{equation} 
Acting with $\Delta_P$ on the scalar $n$-gons only receives contributions from those where a subset of consecutive $\mathbf{k}$ sums to $\mathbf{P}$. The discontinuity then puts the two propagators 
bounding $\mathbf{P}$ on shell, $q^2=(q-\bP)^2=0$, as shown in
Sec.~\ref{poleSM} of the Supplemental Material~\cite{SM}.
We parametrize the solution by
\begin{equation}
 q(t)=\frac{\bP}{2}+\frac{\ii P}{\sqrt8}
       (\epsilon_-t+\epsilon_+t^{-1})\,,
\label{eq: defqt}
\end{equation}
where $\epsilon_\pm$ are transverse null vectors satisfying
$\epsilon_+\cdot\epsilon_-=1$. The cut separates the $n$-gon into two arcs, $(A,B)$, where $\mathbf{P}=\mathbf{P}_A=-\mathbf{P}_B$. The cut condition reduces the three-dimensional loop integral to a one-dimensional contour $\gamma$ encircling the origin. Reversing both arcs gives the same polygon, so $\Pi_A\Pi_B$ counts each polygon twice. Dividing by two, we obtain
\begin{equation}
 \Delta_P C_n=\frac1{8P}\oint_\gamma
 \frac{\dd t}{2\pi\ii t}\,\Pi_A(q_A(t))\Pi_B(q_B(t))\,,
 \label{singlecutmain}
\end{equation}
with $q_A(t)=q(t)$ and $q_B(t)=q(t)-\bP$. On the other hand, from the cutting rules we expect 
\begin{equation}
 \boxed{\displaystyle
 \Delta_P C_n=\sum_{h\in2\mathbb Z}
 \frac{\Delta_P C_{A,|h|}^{h}\,\Delta_P C_{B,|h|}^{-h}}
 {\mathcal P_{|h|}(P)}}\,,
 \label{eq:cosmological-single-cut}
\end{equation}
where $\mathcal P_J(P)=(-P^2/8)^J/(8P)$ is the opposite-helicity two-point function stripped of $N/2$, and $C_{A,|h|}$ is the single spin-$|h|$ multi scalar correlator, where the current operator carries momentum $-\mathbf{P}_A$. For the free O(N) model, it is given as  
\begin{equation}
 C_{X,J}(\epsilon)=\frac12\int\frac{\dd^3q}{(2\pi)^3}
 \frac{(\epsilon\cdot q)^J\Pi_X(q)}
 {q^2(q-\bP_X)^2}.
 \label{currentloop}
\end{equation}
Since
$\epsilon_\pm\cdot q_X(t)=(\ii P/\sqrt8)t^{\pm1}$,
the cut extracts a Laurent moment,
\begin{equation}
 \Delta_P C_{X,J}^h=\frac{(\ii P/\sqrt8)^J}{8P}
 \oint_\gamma\frac{\dd t}{2\pi\ii t}\,t^h\Pi_X(t).
 \label{eq:current-mode}
\end{equation}
Substituting this back into Eq.~\eqref{eq:cosmological-single-cut}, the prefactors combine to $1/(8P)$ for every $h$.
The first contour integral then extracts the coefficient of $t^{-h}$ in $\Pi_A(t)$, and the second that of $t^{h}$ in $\Pi_B(t)$.
Summing their products over $h$ gives the constant term of $\Pi_A(t)\Pi_B(t)$. 

\emph{Triple-cut.---}

It is now straightforward to show that \eqref{eq:TripleCutRep} manifests the triple-cut cutting rule. 
For a partition $\tau=\{A,B,C\}$ the triple-cut
$\Delta_\tau\equiv\Delta_{P_A}\Delta_{P_B}\Delta_{P_C}$
isolate the term in Eq.~\eqref{eq:TripleCutRep} summed over
all orders compatible with $\tau$. The triple-cut then acts as
\begin{equation}
\Delta_\tau C_n= \frac{1}{2P_AP_BP_C}
 \sum_{\sigma=\pm}\prod_{X\in\tau}\Pi_X(q_{X,\sigma})\,.
\end{equation}
The cutting rule now demands 
\begin{equation}
\boxed{\displaystyle \Delta_\tau C_n
=
\sum_{\{h_X\}}
\left(
\Delta_\tau C_{J_AJ_BJ_C}^{h_Ah_Bh_C}
\right)
\prod_{|X|\geq2}
\frac{
\Delta_{P_X}C_{X,J_X}^{-h_X}
}{
\mathcal P_{J_X}(P_X)
}.}
\label{eq:cosmological-triple-cut}
\end{equation}
To see the equivalence, one simply notes that the triple-discontinuity of the three-current correlator is
\begin{equation}
\Delta_\tau C_{J_AJ_BJ_C}^{h_Ah_Bh_C}
=
\frac{
\displaystyle\sum_{\sigma=\pm}
\prod_X(\ii P_X/\sqrt{8})^{J_X}
(t^*_{X,\sigma})^{h_X}
}{
2P_AP_BP_C
}.
\label{eq:central-current-cut}
\end{equation}
where $t$ is the remaining parameter in \eqref{eq: defqt}, and since three propagators of the $C_{J_AJ_BJ_C}$ correlator is put on-shell, this uniquely fixes $t=t^*_{X,\sigma}$.  Using Eq.~\eqref{eq:current-mode}, each triangle
thus factorizes into single cuts sewn to a central
three-point vertex, yielding the cosmological
triple-cutting rule~\eqref{eq:cosmological-triple-cut}.

\subsection*{B. Triple-cut constructibility and uniqueness}

The Cayley determinant representation makes manifest that
the coefficients $b_{\alpha,\tau}$ are invariant under
energy flips. Each triple-cut therefore acts only on the
corresponding triangle integral, reproducing it up to a
factor of eight. The correlator is thus
\emph{triple-cut constructible},
\begin{equation}
 \boxed{\displaystyle C_n=\frac18
 \sum_{\tau=\{A,B,C\}}\Delta_\tau C_n .}
 \label{reconmain}
\end{equation}
We now show that in order for \eqref{reconmain} to be consistent with the single-cut~\eqref{eq:cosmological-single-cut}, combined with Euclidean
regularity, uniquely fixes the relative couplings entering
the higher-spin exchange kernel.

Let's begin with the discontinuity of the spin-$J$ two scalar correlator. For the special kinematics
\begin{equation}
 \bk_{1,2}=(\pm a,0,1),\quad
 \bk_{3,4}=(\pm b\cos\phi,\mp b\sin\phi,-1)\,,
 \label{hsfamily}
\end{equation}
with $a,b>0$. For this choice of momenta, $s=P_{12}=2$, and
the $s$-channel cuts of the two three-point functions are
\begin{equation}
 \begin{aligned}
 \Delta_s C_{12,J}^{h}
 &=\frac{g_J}{8(1+a^2)}
 \left(\frac{1}{\sqrt{2}a}\right)^J,\\
 \Delta_s C_{34,J}^{-h}
 &=\frac{g_J}{8(1+b^2)}
 \left(\frac{1}{\sqrt{2}b}\right)^J e^{\ii h\phi},
 \end{aligned}
\end{equation}
where $J=|h|$ and $g_J$ is the coupling of two scalars
to the spin-$J$ current. Applying the single-cut sewing
rule~\eqref{eq:cosmological-single-cut}, we obtain
\begin{equation}
 4sR^2\Delta_s C_4
 =\mathcal K(z_s)+\mathcal K(\bar z_s),
 \qquad z_s=\frac{e^{2\ii\phi}}{(ab)^2},
 \label{eq: zsDef1}
\end{equation}
where $R=\sqrt{(1+a^2)(1+b^2)}$. The Laurent expansion
of the exchange kernel encodes the couplings
of the entire tower of higher-spin currents.

On the other hand, triple-cut constructibility implies
that only the two triple cuts containing the channel
$s$ contribute to $\Delta_s C_4$. Thus,
\begin{equation}
 \begin{aligned}
 \Delta_s C_4
 &=\frac18\Delta_s
 \left(\Delta_s\Delta_1\Delta_2
 +\Delta_s\Delta_3\Delta_4\right)C_4\,,
 \end{aligned}
 \label{hsconsistency}
\end{equation}
where $\Delta_i\equiv\Delta_{k_i}$.
Consequently, simultaneously flipping $k_1$ and $k_3$
reverses the sign of $\Delta_s C_4$. For coplanar momenta, $\phi=0$, restoring the energy dependence we have
\begin{equation}
 z_s=
 \frac{k_1k_2+1-a^2}{k_1k_2-1+a^2}
 \frac{k_3k_4+1-b^2}{k_3k_4-1+b^2}.
\end{equation}
Simultaneously flipping $k_1$ and $k_3$ thus sends
$z_s\to1/z_s$. Comparing with Eq.~\eqref{eq: zsDef1}
and analytically continuing in $z$, we obtain
\begin{equation}
 \mathcal K(1/z)=-\mathcal K(z).
 \label{inversionmain}
\end{equation}

To further constrain the kernel, note that each
four-point triangle contains precisely one internal
diagonal, so that
\begin{equation}
 \begin{aligned}
 C_4=\sum_{P=s,t,u}\frac12\Delta_PC_4
 =\sum_{P=s,t,u}\frac{
 \mathcal K(z_P)+\mathcal K(\bar z_P)}{8Pk_1k_2k_3k_4}.
 \end{aligned}
 \label{fourreconstruction}
\end{equation}
Importantly, $C_4$ must be regular in Euclidean
kinematics. Hence, any poles in $\mathcal K(z_P)$
must cancel among the different channels. As we show in \ref{hsbootstrap}, this implies that $\mathcal K(z)$ can only have a single pole at $z=1$. Together with
$\mathcal K(0)=-\mathcal K(\infty)=1$, this fixes
\begin{equation}
 \boxed{\displaystyle \mathcal K(z)=\frac{1+z}{1-z}\,,}
 \label{uniqueKernel}
\end{equation}
so $g_J^2=1$ for every even spin.

Higher-spin symmetry leads to the same result: conservation of
the spin-four charge across the cut requires $g_{J+2}^2=g_J^2$.
In this sense, the consistency
of single and triple cuts, together with Euclidean
regularity, is an \emph{on-shell avatar of higher-spin
symmetry}.

\subsection*{C. Recursion at fixed cyclic order}

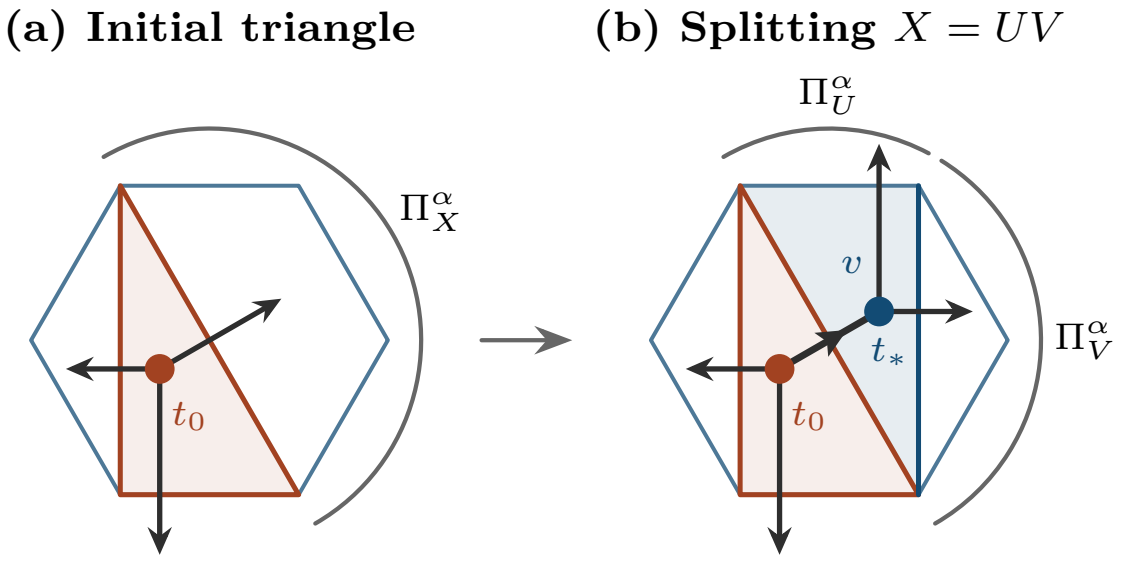
\begin{figure}[!tb]
\centering
\begin{tikzpicture}[x=1cm,y=1cm,line cap=round,line join=round,
 every node/.style={font=\scriptsize,inner sep=1pt},
 internal flow/.style={postaction={decorate},decoration={markings,
   mark=at position #1 with {\arrow{Stealth[length=5.5pt,width=5pt,inset=1.1pt]}}}},
 outgoing/.style={-{Stealth[length=5.2pt,width=4.5pt]}}]
 \newcommand{\splithexagon}{%
  \coordinate (a) at (120:1.18); \coordinate (b) at (60:1.18); \coordinate (c) at (0:1.18);
  \coordinate (d) at (-60:1.18); \coordinate (e) at (-120:1.18); \coordinate (f) at (180:1.18);
  \coordinate (r) at (210:.38); \coordinate (v) at (30:.38);}
 \newcommand{\initialtriangle}{%
  \draw[blueink!75,line width=.75pt] (a)--(b)--(c)--(d)--(e)--(f)--cycle;
  \draw[clay,line width=.95pt] (a)--(d)--(e)--cycle;
  \draw[black!82,line width=1pt,outgoing] (r)--({-.95,0}|-r);
  \draw[black!82,line width=1pt,outgoing] (r)--(r|-{0,-1.42});}
 \begin{scope}
  \node[font=\footnotesize\bfseries] at (0,2.05) {(a) Initial triangle};
  \splithexagon
  \fill[clay!9] (a)--(d)--(e)--cycle;
  \initialtriangle
  \draw[black!82,line width=1pt,outgoing] (r)--(30:.55);
  \fill[clay] (r) circle (2.8pt); \node[clay] at (-.13,-.5) {$t_0$};
  \draw[black!60,line width=.8pt] (120:1.4) arc[start angle=120,end angle=-60,radius=1.4];
  \node at (30:1.7) {$\Pi_X^\alpha$};
 \end{scope}
 \draw[-{Stealth[length=2.5mm]},line width=.8pt,black!60] (1.8,0)--(2.4,0);
 \begin{scope}[xshift=4.1cm]
  \node[font=\footnotesize\bfseries] at (0,2.05) {(b) Splitting $X=UV$};
  \splithexagon
  \fill[clay!9] (a)--(d)--(e)--cycle; \fill[blueink!10] (a)--(b)--(d)--cycle;
  \initialtriangle
  \draw[blueink,line width=.95pt] (b)--(d);
  \draw[black!82,line width=1.3pt,internal flow=.68] (r)--(v);
  \draw[black!82,line width=1pt,outgoing] (v)--(v|-{0,1.3});
  \draw[black!82,line width=1pt,outgoing] (v)--({.95,0}|-v);
  \fill[clay] (r) circle (2.8pt); \fill[blueink] (v) circle (2.8pt);
  \node[clay] at (-.13,-.5) {$t_0$}; \node[blueink] at (.15,.5) {$v$}; \node[blueink] at (.4,-.08) {$t_*$};
  \draw[black!60,line width=.8pt] (120:1.4) arc[start angle=120,end angle=62,radius=1.4];
  \draw[black!60,line width=.8pt] (58:1.4) arc[start angle=58,end angle=-60,radius=1.4];
  \node at (90:1.62) {$\Pi_U^\alpha$}; \node at (0:1.7) {$\Pi_V^\alpha$};
 \end{scope}
\end{tikzpicture}
\caption{One step of the recursion~\eqref{splitresmain}. (a)~The initial triangle, with solution $t_0$, and the arc $X$.
(b)~A pole $t_*$ splits $X=UV$ and adds the triangle $v$ along $P_X$. The dual cubic tree (black) gains one vertex and one internal edge.}
\label{fig:split}
\end{figure}

As we have seen, by putting propagators on-shell we can split an arc into two subarcs. This motivates us to begin with the representation in \eqref{eq:TripleCutRep}, and to iteratively expand the three arcs into subarcs until we reach $\Pi^{\alpha}_{k_i}=1$.  This can be achieved by invoking the trivial identity: 
\begin{equation}
 \Pi_X^\alpha(t_0)=-\frac12\oint_{t_0}
 \frac{\dd t}{2\pi\ii t}\,\mathcal K(t/t_0)\Pi_X^\alpha(q(t))\,,
 \label{arcrecmain}
\end{equation}
where the contour is counterclockwise encircling the pole in 
$\mathcal K(t/t_0)$ at $t=t_0$. Here $t_0$ is the cut solution of the initial triangle [Fig.~\ref{fig:split}(a)]. For $|X|\ge2$ the arc vanishes at zero and infinity
for generic momenta. Thus by contour deformation, the RHS picks up poles that split $X=UV$ into two
nonempty consecutive arcs. Each pole $t_*$ adds a triangle $v$ with sides $P_X,P_U,P_V$ [Fig.~\ref{fig:split}(b)].
With $q_U=q(t_*)$ and $q_V=q_U-\bP_U$ the momenta entering the two arcs, this gives
\begin{equation}
 \Pi_X^\alpha(t_0)=
 \sum_{X=UV,\,\chi_v}
 \frac{\chi_v\,\mathcal K(t_*/t_0)}{2P_U P_V}
 \Pi_U^\alpha(q_U)\Pi_V^\alpha(q_V).
 \label{splitresmain}
\end{equation}
Here $\chi_v=\pm1$ labels the two roots $t_*$ of $(q(t)-\bP_U)^2=0$,
with $t_*\partial_t(q(t)-\bP_U)^2|_{t_*}=\chi_v P_U P_V$.

Each splitting introduces an independent choice of the two
on-shell solutions of the new triangle, since the pole equation
is independent of the parent solution $t_0$. Including the two
solutions of the initial triangle $r$, labelled by
$\chi_r=\pm1$, a triangulation thus admits $2^{n-2}$
assignments of $\{\chi_v\}$.

Iterating the recursion until only single legs remain generates
a triangulation of the ordered polygon, or equivalently its dual
planar cubic tree $\cT$. Each external energy and internal
diagonal appears once in the denominator. Every triangle except
the initial one contributes a Jacobian sign $\chi_v$, while the
two initial solutions enter with equal weight. Since any triangle
can serve as the initial one, the resulting signed multiplicity is
\begin{equation}
 \sum_r\prod_{v\ne r}\chi_v=\kappa M_{\cT}\,,
 \qquad
 \kappa=\prod_v\chi_v\,,\quad
 M_{\cT}=\sum_v\chi_v\,.
 \label{signedmultiplicity}
\end{equation}
To express the exchange kernels in spinor variables, it is
convenient to trade the vertex signs for signed energies
$E_e=\eta_eP_e$ on the internal edges. Choosing all external
energy signs positive except for a reference leg $h$ with
$\eta_h=\kappa$, the two parametrizations are related by
\begin{equation}
 \chi_v=\prod_{f\ni v}\eta_f\,,
 \qquad
 \eta_e=\prod_{v\in\cT_e}\chi_v\,,
 \label{marks}
\end{equation}
where $\cT_e$ is the component separated from $h$ by cutting
the internal edge $e$.

Consider the two triangles sharing a diagonal $e$ and label
the sides of the resulting quadrilateral $a,b,c,d$ in cyclic
order. Let $a,b$ belong to the new triangle $L$ and $c,d$ to
its parent $R$, as in Fig.~\ref{fig:split}(b). The diagonal
$I$ carries momentum $\bP_I=\bP_a+\bP_b=-(\bP_c+\bP_d)$
and signed energy $e_I=E_e$. For each side $X$, write
$e_X=\eta_XP_X$, with $P_i=k_i$ on external legs.

The two triangle solutions are selected by
$\chi_L=\eta_a\eta_b\eta_e$ and $\chi_R=\eta_c\eta_d\eta_e$
according to Eq.~\eqref{marks}. Denote their cut parameters
in the common frame of Eq.~\eqref{eq: defqt} by
$t_{L,\chi_L}=t_*$ and $t_{R,\chi_R}=t_0$.
Using $(e_X\mathbf1+\bP_X\cdot\boldsymbol\sigma)\varepsilon
=\la_X\bla_X^t$, one can show that, for a suitable
normalization of the internal spinors,
\begin{equation}
 \begin{aligned}
 \frac{\langle aI\rangle\langle bI\rangle}
 {(e_a+e_b-E_e)\langle ab\rangle}
 &=-2\ii E_e\,t_{L,\chi_L}^{\eta_e}\,,\\
 \frac{[cI][dI]}
 {(e_c+e_d+E_e)[cd]}
 &=\frac{1}{2\ii E_e}\,t_{R,\chi_R}^{-\eta_e}\,.
 \end{aligned}
 \label{triangleparameters}
\end{equation}
Reversing $E_e$ exchanges the two solutions on each triangle
and interchanges the transverse polarizations, accounting
for the exponents $\pm\eta_e$. The spinor normalization
cancels in the product,
\begin{equation}
 w_e\!\equiv\!
 \frac{\langle aI\rangle\langle bI\rangle}
 {(e_a+e_b-E_e)\langle ab\rangle}
 \frac{[cI][dI]}{(e_c+e_d+E_e)[cd]}
 =-\left(\frac{t_*}{t_0}\right)^{\eta_e}.
 \label{spinortower}
\end{equation}
The inversion property~\eqref{inversionmain} then gives
\[
 \frac{\mathcal K(t_*/t_0)}{2P_e}
 =\frac{\eta_e\,\mathcal K(-w_e)}{2P_e}
 =\frac{\mathcal K(-w_e)}{2E_e}\,.
\]
Combining the exchange factors on all internal edges with
the signed multiplicity~\eqref{signedmultiplicity}, we obtain
\begin{equation}
 \boxed{\displaystyle
 8 I_n^\alpha\prod_i k_i=
 \sum_{\substack{\cT\ {\rm planar\ in}\ \alpha\\
                  \kappa,\boldsymbol\eta}}
 \frac{\kappa M_{\cT}}{2}
 \prod_{e\in E_{\rm int}(\cT)}
 \frac{\mathcal K(-w_e)}{2E_e}\,.}
 \label{orderedtrace}
\end{equation}
Here $\kappa$ and the internal signs
$\boldsymbol\eta=\{\eta_e\}$ are summed independently over
$\pm1$. The factor of $1/2$ comes from averaging over the
two solutions of the initial triangle in Eq.~\eqref{triplecut}.

Finally, each labelled cubic tree admits $2^{n-3}$ cyclic
orders up to reversal, corresponding to the two possible
relative orientations across each internal edge. Reversing
the orientation on one side of $e$ interchanges $a,b$ or
$c,d$ in Eq.~\eqref{spinortower}, sending $w_e\to-w_e$.
The sum over cyclic orders in Eq.~\eqref{polygon} therefore
acts independently on each edge,
\[
 \frac{\mathcal K(-w_e)+\mathcal K(w_e)}{2E_e}
 =\frac{\mathcal K(w_e^2)}{E_e}\,.
\]
Thus each labelled tree enters the full correlator once,
with the exchange on every internal edge projected onto the
even-spin tower~\cite{DLgrass},
$\mathcal K(w_e^2)=1+2\sum_{J=2,4,\ldots}w_e^J$.
Identifying individual terms with bulk exchange diagrams
would require a prescription for sources, states and
contact terms~\cite{BEPS,Neiman}.

\section*{III. The orthogonal Grassmannian}

We seek a single integral whose residues give the
planar trees in Eq.~\eqref{orderedtrace} at fixed $\alpha$.
Multiplying by $k_i$ on each leg shifts the scalar
weight from one to two. At this weight, integrals on
$\OG(n,2n)$ solve the homogeneous conformal Ward
identities~\cite{CG,BD}.
For
$\Lambda=\left(\begin{smallmatrix}\la\\ \bla\end{smallmatrix}\right)$ and
$\Omega=\left(\begin{smallmatrix}0&I_n\\ I_n&0\end{smallmatrix}\right)$,
the general form at fixed cyclic order $\alpha$ is
\begin{equation}
 \int_{\Gamma_\alpha}\dd C\,\mathcal I_\alpha(C)\,
 \delta^{n(n+1)/2}(C\Omega C^t)\,\delta^{2n}(C\Omega\Lambda),
 \label{OGansatz}
\end{equation}
where $\dd C=\dd^{n\times 2n}C/\operatorname{vol}\GL(n)$
and $\Lambda$ stacks the two $n\times2$ spinor matrices.
Conformal symmetry leaves $\mathcal I_\alpha$ and
$\Gamma_\alpha$ undetermined. We determine both from
the ordered expansion, starting with $\kappa=+1$.

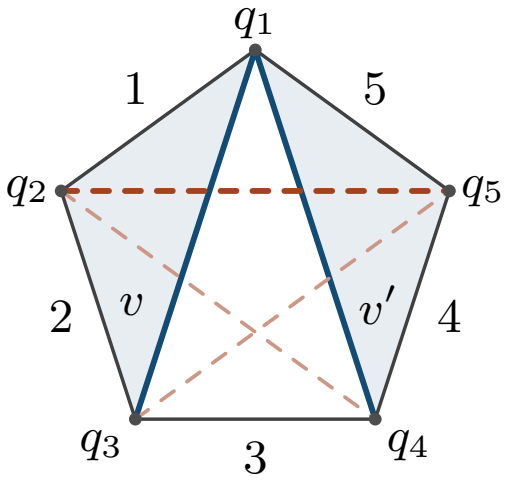
\begin{figure}[!tb]
\centering
\begin{tikzpicture}[x=1cm,y=1cm,line cap=round,line join=round,
 every node/.style={font=\small,inner sep=2pt}]
 \foreach \k in {1,...,5} \coordinate (q\k) at ({90+72*(\k-1)}:1.35);
 \fill[blueink!10] (q1)--(q2)--(q3)--cycle;
 \fill[blueink!10] (q1)--(q4)--(q5)--cycle;
 \draw[black!75,line width=.65pt] (q1)--(q2)--(q3)--(q4)--(q5)--cycle;
 \draw[blueink,line width=1.1pt] (q1)--(q3) (q1)--(q4);
 \draw[clay,line width=1.1pt,dashed] (q2)--(q5);
 \draw[clay!55,line width=.7pt,dashed] (q2)--(q4) (q3)--(q5);
 \foreach \k in {1,...,5} \fill[black!70] (q\k) circle (1.2pt);
 \node[above] at (q1) {$q_1$}; \node[left] at (q2) {$q_2$};
 \node[below left] at (q3) {$q_3$}; \node[below right] at (q4) {$q_4$};
 \node[right] at (q5) {$q_5$};
 \node at (126:1.35) {$1$}; \node at (198:1.35) {$2$};
 \node at (270:1.35) {$3$}; \node at (342:1.35) {$4$};
 \node at (54:1.35) {$5$};
 \node at (-.815,-.335) {$v$}; \node at (.815,-.335) {$v'$};
\end{tikzpicture}
\caption{Two roles of a diagonal at five points.
The solid diagonals $(13),(14)$ have lengths $P_{12},P_{45}$
and carry the exchange kernels. The dashed diagonals
$(24),(25),(35)$ select the residue. The highlighted diagonal
$(25)$ pairs the shaded triangles $v$ and $v'$.}
\label{fig:pentagon}
\end{figure}

\subsection*{A. From a cubic tree to a path matrix}

Number the legs consecutively in $\alpha$ as in
Eq.~\eqref{polygon}. Label the columns of $C$ by
$(\bar1,\ldots,\bar n,1,\ldots,n)$ in the order of the
spinors in $\Lambda$. On the $+$ component of $\OG(n,2n)$
we choose the gauge $C=(I_n\mid c)$, so $c^t=-c$.

We seek to encode the cubic tree $\cT$ in the Grassmannian
while retaining the edge variables as the fundamental
degrees of freedom. Each entry $c_{ab}$ with $a\ne b$ singles
out two external legs and hence a unique path through the tree.
Assigning a parameter $t_f$ to each external leg and internal
edge, we define the \emph{path matrix}
\begin{equation}
 c_{ab}=-s_{ab}\!\!\prod_{f\in\operatorname{path}_{\cT}(a,b)}t_f,
 \label{pathmatrix}
\end{equation}
where $s_{ab}=+1$ for $a<b$ and $-1$ for $a>b$.
The $2n-3$ parameters match the independent
constraints in $C\Omega\Lambda=0$ after momentum conservation.
As shown in Sec.~\ref{localsew}, for either sign $\eta_e=\pm1$
these constraints fix $(t_e^*)^2=-w_e$ on each
internal edge. Localizing the measure
$\bigwedge_f\dd t_f$ gives the propagators $\prod_e(2E_e)^{-1}$
and an extra factor $(2^{n-2}\prod_f t_f)^{-1}$, which the
Grassmannian residue must cancel.

To localize a general $c$ on the path matrix, we need poles
that enforce its factorization properties. Cutting an internal edge $e$ separates the leaves
into two sets. Every path across the split passes through $e$,
so its weight factorizes into a contribution from each side
and the common factor $t_e$. The corresponding block of $c$
thus has rank one. For any two leaves $i_1,i_2$ on one side
and $j_1,j_2$ on the other,
\begin{equation}
 c_{i_1j_1}c_{i_2j_2}-c_{i_1j_2}c_{i_2j_1}=0.
 \label{pathrank}
\end{equation}
The converse is crucial. When all off-diagonal entries are
nonzero, imposing Eq.~\eqref{pathrank} for every split
suffices to recover the path matrix.
We can therefore use these minors to define the contour.

\subsection*{B. One integral for all triangulations}

The minors in Eq.~\eqref{pathrank} are redundant. To select
an independent set, consider the path between two internal
vertices of $\cT$. At each end, two branches extend away from
the path. Choosing one leaf on each branch gives a minor of
the form~\eqref{pathrank}. One
such minor per unordered pair of vertices suffices, regardless
of which leaves we choose. This gives $(n-2)(n-3)/2$ independent
conditions, precisely the codimension of the path matrices
in $\OG(n,2n)$.

The freedom to choose the leaves lets us use a common set of
minors for all trees of cyclic order $\alpha$. In the dual
$n$-gon, each internal vertex corresponds to a triangle.
Given two triangles, join their corners opposite the sides
facing one another. This gives an \emph{uncut diagonal}, one
absent from the triangulation. Conversely, the first and last
triangles traversed by an uncut diagonal recover the pair.
For example, in Fig.~\ref{fig:pentagon} the dashed diagonal
$(25)$ pairs the two shaded triangles.

The diagonal $(ij)$ joins $q_i$ and $q_j$. Its endpoints
are incident on sides $i-1,i$ and $j-1,j$, respectively,
with indices taken modulo $n$. For an uncut diagonal
these four legs give the rank condition~\eqref{pathrank}
\begin{equation}
 S_{ij}=\minor{i-1,i}{j-1,j}=0,
 \label{polecondition}
\end{equation}
where $\minor{ab}{rs}$ is the maximal minor obtained by
replacing columns $\bar a,\bar b$ of $\bar R=(\bar1\cdots\bar n)$
by $r,s$ in place. In our gauge,
$\minor{ab}{rs}=c_{ar}c_{bs}-c_{as}c_{br}$.

The key point is that $S_{ij}$ depends only on the diagonal
and the cyclic order. The triangulation specifies which
poles the contour $\Gamma_{\alpha,\cT,+}$ encircles.
In Fig.~\ref{fig:pentagon} these are $S_{24}=S_{25}=S_{35}=0$,
leaving $(13)$ and $(14)$ to carry the two sewing kernels.
A diagonal can thus supply a pole for one tree and a sewing
kernel for another. This dual role of the diagonals was inspired
by Lee's talk~\cite{LeeIAS}; see also Ref.~\cite{DeLeePrep}.
To realize both roles with the same
factor, we take the product over \emph{all} diagonals,
\begin{equation}
 \boxed{\displaystyle
 \mathcal I_\alpha(C)=\frac{(\bar R)^{(n-2)(n-3)/2}}{(-2)^{(n-2)(n-3)/2}}
 \prod_{(ij)\in\mathcal D}\frac{-(T_{ij}+U_{ij})}{\minor{j}{i}S_{ij}} ,}
 \label{unifiedOG}
\end{equation}
where $\mathcal D$ is the set of diagonals
$(ij)$ with $i<j$. The other two pairings of
the four labels in $S_{ij}$ give
\begin{equation}
 \begin{aligned}
 T_{ij}&=\minor{i-1,j-1}{i,j},\\
 U_{ij}&=\minor{i-1,j}{i,j-1}.
 \end{aligned}
 \label{Dij}
\end{equation}
For each diagonal $e=(ij)$ in the triangulation,
the ratio of minors on the localized path matrix gives the
sewing kernel,
\begin{equation}
 \mathcal K(-w_e)=
 \left.\frac{-(T_e+U_e)}{S_e}\right|_{c(t_f^*)},
 \label{sewkernel}
\end{equation}
while for the uncut diagonals taking the residues at $S_{ij}=0$
leaves the numerators $-(T_{ij}+U_{ij})$. Together with the
residue Jacobian from $\partial S/\partial c$, the prefactor
in Eq.~\eqref{unifiedOG} and
$\prod_{\mathcal D}1/\minor{j}{i}$, they give
$2^{n-2}\prod_f t_f$. This cancels the extra factor in the
kinematic Jacobian, leaving one propagator and one sewing
kernel per internal edge.

The power of $\bar R$ restores $\GL(n)$ invariance and equals
one in our chart. For the negative component ($\kappa=-1$),
we exchange columns $h$ and $\bar h$ of $C$ for the reference
leg $h$ before applying Eq.~\eqref{unifiedOG}.
The details of the integrand and the contour are in
Sec.~\ref{local}. The Grassmannian result also makes the
cosmological infinite-spin cutting rule manifest, as shown in
Sec.~\ref{fivept}.

\section*{IV. Outlook}

We have shown that one Grassmannian integrand unifies all
triangulations at fixed cyclic order. Each triangulation selects its
own contour, but the relative weights $\kappa M_{\mathcal T}/2$ of
these contours are still fixed by the cuts. Can geometry explain them
as well?

A clue comes from the geometry of momentum space.
At fixed external energies, each triangulation of the
momentum polygon provides a set of action-angle coordinates
$(P_e,\phi_e)$, where $P_e$ is the length of a diagonal
and $\phi_e$ the oriented dihedral angle between the two
triangles sharing it. The associated volume form
\[
 \dd\mu_n=\bigwedge_e\dd P_e\wedge\dd\phi_e
\]
is independent of the triangulation~\cite{KapovichMillson}.
Remarkably, the exchange variable takes the form
$w_e=R_e\,e^{\ii\eta_e\phi_e}$, where $R_e$ depends only
on the side lengths and energy signs. Together with
\[
 \mathcal K(-w)\,\dd\log w
 =\dd\log\frac{w}{(1+w)^2}\,,
\]
and since $\dd\log R_e$ drops out upon wedging with all
$\dd P_f$, the cubic-tree representation~\eqref{orderedtrace}
lifts to a logarithmic form,
\begin{multline}
 \Omega_n^\alpha\equiv
 8I_n^\alpha\prod_i k_i\,\dd\mu_n\\
 =\sum_{\mathcal T,\kappa,\{\eta_e\}}
 \frac{\kappa M_{\mathcal T}}{2}
 \bigwedge_{e\in E_{\rm int}(\mathcal T)}
 \left[
 \frac{\dd\log E_e}{2\ii}\wedge
 \dd\log\frac{w_e}{(1+w_e)^2}
 \right].
\end{multline}

For scattering amplitudes, projectivity of the analogous form fixes the
relative signs of the cubic trees~\cite{ABHY}. We expect a similar
condition to fix the weights $\kappa M_{\mathcal T}/2$ here.
If so, $\Omega_n^\alpha$ may be the canonical form of a positive
geometry~\cite{ABPcosmo,ATamp,He:2022cup, ABJMamp} in the space of momentum
polygons.

It will also be interesting to extend our analysis to supersymmetric vector models, where  $\mathcal N=2$ Grassmannian~\cite{BD,Bala:2026bdx} has shown to exhibit a simpler starting point for exploration of geometry.

\section*{Acknowledgments}
The authors would like to thank Hayden Lee in communication with regards to the draft. 
Y.-t. Huang and Y. Liu are supported by the National Science and Technology Council (NSTC) of Taiwan, Grant No. 112-2628-M-002-003-MY3 and
114-2923-M-002-011-MY5.
C.-K. Kuo and J. Mei are funded by the European Union (ERC, UNIVERSE PLUS, 101118787). Views and opinions expressed are, however, those of the author(s) only and do not necessarily reflect those of the European Union or the European Research Council Executive Agency. Neither the European Union nor the granting authority can be held responsible for them. The authors
used AI tools, including Codex (OpenAI) and Claude (Anthropic), for assistance with literature searches, exploratory calculations, coding, developing and checking
arguments, and language editing. The authors independently verified all results and arguments and take full responsibility for the scientific content of this work.
\begin{orderedreferences}{99}

\bibitem{KP}
I.~R.~Klebanov and A.~M.~Polyakov,
\emph{AdS dual of the critical $O(N)$ vector model},
\href{https://doi.org/10.1016/S0370-2693(02)02980-5}%
  {Phys. Lett. B \textbf{550}, 213 (2002)},
\arxiv{hep-th/0210114}.

\bibitem{Vasiliev}
M.~A.~Vasiliev,
\emph{Consistent equations for interacting gauge fields of all spins
in $3+1$ dimensions},
\href{https://doi.org/10.1016/0370-2693(90)91400-6}%
  {Phys. Lett. B \textbf{243}, 378 (1990)}.

\bibitem{GY}
S.~Giombi and X.~Yin,
\emph{Higher spin gauge theory and holography: the three-point
functions},
\href{https://doi.org/10.1007/JHEP09(2010)115}%
  {JHEP \textbf{09} (2010) 115},
\arxiv{0912.3462}.

\bibitem{FF}
M.~Flato and C.~Fronsdal,
\emph{One massless particle equals two Dirac singletons.
VI. Elementary particles in a curved space},
\href{https://doi.org/10.1007/BF00400170}%
  {Lett. Math. Phys. \textbf{2}, 421 (1978)}.

\bibitem{DLcorr}
S.~De and H.~Lee,
\emph{Higher-spin correlators in dS},
\href{https://doi.org/10.1007/JHEP11(2026)062}%
  {JHEP \textbf{11} (2026) 062},
\arxiv{2608.05278}.

\bibitem{GY2}
S.~Giombi and X.~Yin,
\emph{Higher spins in AdS and twistorial holography},
\href{https://doi.org/10.1007/JHEP04(2011)086}%
  {JHEP \textbf{04} (2011) 086},
\arxiv{1004.3736}.

\bibitem{DV}
V.~E.~Didenko and M.~A.~Vasiliev,
\emph{Test of the local form of higher-spin equations
via AdS/CFT},
\href{https://doi.org/10.1016/j.physletb.2017.09.091}%
  {Phys. Lett. B \textbf{775}, 352 (2017)},
\arxiv{1705.03440}.

\bibitem{MZ}
J.~Maldacena and A.~Zhiboedov,
\emph{Constraining conformal field theories with a higher spin
symmetry},
\href{https://doi.org/10.1088/1751-8113/46/21/214011}%
  {J. Phys. A \textbf{46}, 214011 (2013)},
\arxiv{1112.1016}.

\bibitem{CS}
N.~Colombo and P.~Sundell,
\emph{Higher spin gravity amplitudes from zero-form charges},
\arxiv{1208.3880} [hep-th] (2012).

\bibitem{DS}
V.~E.~Didenko and E.~D.~Skvortsov,
\emph{Exact higher-spin symmetry in CFT:
all correlators in unbroken Vasiliev theory},
\href{https://doi.org/10.1007/JHEP04(2013)158}%
  {JHEP \textbf{04} (2013) 158},
\arxiv{1210.7963}.

\bibitem{BBFS}
R.~Bonezzi, N.~Boulanger, D.~De Filippi, and P.~Sundell,
\emph{Noncommutative Wilson lines in higher-spin theory
and correlation functions of conserved currents
for free conformal fields},
\href{https://doi.org/10.1088/1751-8121/aa8efa}%
  {J. Phys. A \textbf{50}, 475401 (2017)},
\arxiv{1705.03928}.

\bibitem{NeimanTwistor}
Y.~Neiman,
\emph{The holographic dual of the Penrose transform},
\href{https://doi.org/10.1007/JHEP01(2018)100}%
  {JHEP \textbf{01} (2018) 100},
\arxiv{1709.08050}.

\bibitem{ST}
C.~Sleight and M.~Taronna,
\emph{Higher spin interactions from conformal field theory:
the complete cubic couplings},
\href{https://doi.org/10.1103/PhysRevLett.116.181602}%
  {Phys. Rev. Lett. \textbf{116}, 181602 (2016)},
\arxiv{1603.00022}.

\bibitem{BEPS}
X.~Bekaert, J.~Erdmenger, D.~Ponomarev, and C.~Sleight,
\emph{Quartic AdS interactions in higher-spin gravity from conformal
field theory},
\href{https://doi.org/10.1007/JHEP11(2015)149}%
  {JHEP \textbf{11} (2015) 149},
\arxiv{1508.04292}.

\bibitem{Meltzer}
D.~Meltzer,
\emph{The inflationary wavefunction from analyticity and
factorization},
\href{https://doi.org/10.1088/1475-7516/2021/12/018}%
  {JCAP \textbf{12} (2021) 018},
\arxiv{2107.10266}.

\bibitem{GJP}
H.~Goodhew, S.~Jazayeri, and E.~Pajer,
\emph{The cosmological optical theorem},
\href{https://doi.org/10.1088/1475-7516/2021/04/021}%
  {JCAP \textbf{04} (2021) 021},
\arxiv{2009.02898}.

\bibitem{MP}
S.~Melville and E.~Pajer,
\emph{Cosmological cutting rules},
\href{https://doi.org/10.1007/JHEP05(2021)249}%
  {JHEP \textbf{05} (2021) 249},
\arxiv{2103.09832}.

\bibitem{GJLP}
H.~Goodhew, S.~Jazayeri, M.~H.~G.~Lee, and E.~Pajer,
\emph{Cutting cosmological correlators},
\href{https://doi.org/10.1088/1475-7516/2021/08/003}%
  {JCAP \textbf{08} (2021) 003},
\arxiv{2104.06587}.

\bibitem{Neiman}
Y.~Neiman,
\emph{New diagrammatic framework for higher-spin gravity},
\href{https://doi.org/10.1103/PhysRevLett.130.171601}%
  {Phys. Rev. Lett. \textbf{130}, 171601 (2023)},
\arxiv{2209.02185}.

\bibitem{CG}
M.~Arundine, D.~Baumann, M.~H.~G.~Lee, G.~L.~Pimentel, and F.~Rost,
\emph{The cosmological Grassmannian},
\arxiv{2602.07117} [hep-th] (2026).

\bibitem{BD}
Y.-t.~Huang, C.-K.~Kuo, Y.~Liu, and J.~Mei,
\emph{Beyond discontinuities: cosmological WFCs and the
supersymmetric orthogonal Grassmannian},
\href{https://doi.org/10.1007/JHEP12(2026)074}%
  {JHEP \textbf{12} (2026) 074},
\arxiv{2604.08512}.

\bibitem{Bala:2026bdx}
A.~Bala, S.~Jain, D.~K.~S. and A.~A.~Rao,
\emph{Super-Grassmannians for $\mathcal{N}=2$ to $4$ SCFT$_3$:
From AdS$_4$ Correlators to $\mathcal{N}=4$ SYM scattering Amplitudes},
\arxiv{2604.07503}.

\bibitem{DLgrass}
S.~De and H.~Lee,
\emph{Higher-spin Grassmannian},
\href{https://doi.org/10.1103/9mlr-dnnz}%
  {Phys. Rev. D \textbf{114}, L101901 (2026)},
\arxiv{2603.24656}.

\bibitem{NPRST}
M.~Nabavi, G.~L.~Pimentel, F.~Rost, M.~dos Santos, and J.~Trnka,
\emph{de Sitter gluon correlators in momentum space},
\arxiv{2610.28724} [hep-th] (2026).

\bibitem{Melrose}
D.~B.~Melrose,
\emph{Reduction of Feynman diagrams},
\href{https://doi.org/10.1007/BF02832919}%
  {Nuovo Cimento \textbf{40}, 181 (1965)}.

\bibitem{Petersson}
B.~Petersson,
\emph{Reduction of a one-loop Feynman diagram with $n$ vertices in
$m$-dimensional Lorentz space},
\href{https://doi.org/10.1063/1.1704747}%
  {J. Math. Phys. \textbf{6}, 1955 (1965)}.

\bibitem{Schnetz}
O.~Schnetz,
\emph{The geometry of one-loop amplitudes},
\arxiv{1010.5334} [hep-th] (2010).

\bibitem{SM}
See Supplemental Material for the energy flip and single-cut
sewing, the exchange kernel, localization of the path matrix,
the Grassmannian integrand and its contour, and the five- and
six-point cuts. It includes Refs.~\cite{ABDG,BJ,YMGrass}.

\bibitem{ABHY}
N.~Arkani-Hamed, Y.~Bai, S.~He, and G.~Yan,
\emph{Scattering forms and the positive geometry of kinematics,
color and the worldsheet},
\href{https://doi.org/10.1007/JHEP05(2018)096}%
  {JHEP \textbf{05} (2018) 096},
\arxiv{1711.09102}.

\bibitem{LeeIAS}
H.~Lee,
\href{https://www.ias.edu/video/grassmannian}{\emph{The $O(N)$ Grassmannian}},
High Energy Theory Seminar, Institute for Advanced Study,
Princeton, October 5, 2026.

\bibitem{DeLeePrep}
S.~De and H.~Lee, in preparation.

\bibitem{PSS}
D.~Ponomarev, E.~Sezgin, and E.~Skvortsov,
\emph{On one loop corrections in higher spin gravity},
\href{https://doi.org/10.1007/JHEP11(2019)138}%
  {JHEP \textbf{11} (2019) 138},
\arxiv{1904.01042}.

\bibitem{ABDG}
S.~Abreu, R.~Britto, C.~Duhr, and E.~Gardi,
\emph{Cuts from residues: the one-loop case},
\href{https://doi.org/10.1007/JHEP06(2017)114}%
  {JHEP \textbf{06} (2017) 114},
\arxiv{1702.03163}.

\bibitem{BJ}
A.~Bala and S.~Jain,
\emph{Towards a cosmological Parke--Taylor formula I},
\arxiv{2612.06424} [hep-th] (2026).

\bibitem{YMGrass}
M.~Arundine, D.~Baumann, L.~de Gennaro, C.-K.~Kuo, M.~H.~G.~Lee,
G.~L.~Pimentel, and F.~Rost,
\emph{Yang--Mills and gravity from Grassmannians},
\arxiv{2612.31480} [hep-th] (2026).

\bibitem{KapovichMillson}
M.~Kapovich and J.~J.~Millson,
\emph{The symplectic geometry of polygons in Euclidean space},
\href{https://doi.org/10.4310/jdg/1214459218}%
  {J. Differential Geom. \textbf{44}, 479 (1996)}.

\bibitem{ABPcosmo}
N.~Arkani-Hamed, P.~Benincasa and A.~Postnikov,
\emph{Cosmological Polytopes and the Wavefunction of the Universe},
\arxiv{1709.02813}.

\bibitem{ATamp}
N.~Arkani-Hamed and J.~Trnka,
\emph{The Amplituhedron},
\href{https://doi.org/10.1007/JHEP10(2014)030}%
  {JHEP \textbf{10}, 030 (2014)},
\arxiv{1312.2007}.

\bibitem{He:2022cup}
S.~He, C.-K.~Kuo, Z.~Li and Y.-Q.~Zhang,
\emph{All-Loop Four-Point Aharony-Bergman-Jafferis-Maldacena
Amplitudes from Dimensional Reduction of the Amplituhedron},
\href{https://doi.org/10.1103/PhysRevLett.129.221604}%
  {Phys. Rev. Lett. \textbf{129}, 221604 (2022)},
\arxiv{2204.08297}.

\bibitem{ABJMamp}
S.~He, Y.-t.~Huang and C.-K.~Kuo,
\emph{The ABJM Amplituhedron},
\href{https://doi.org/10.1007/JHEP09(2023)165}%
  {JHEP \textbf{09}, 165 (2023)},
\arxiv{2306.00951}.

\end{orderedreferences}

\onecolumngrid
\clearpage
\makeatletter
\do@output@MVL{\global\c@page=1\relax\gdef\thepage{S\arabic{page}}}
\makeatother
\setcounter{figure}{0}
\renewcommand{\thefigure}{S\arabic{figure}}
\renewcommand{\theHfigure}{supplement.\arabic{figure}}
\setcounter{equation}{0}
\renewcommand{\theequation}{S\arabic{equation}}
\renewcommand{\theHequation}{supplement.\arabic{equation}}
\setcounter{section}{0}
\renewcommand{\thesection}{S\arabic{section}}
\renewcommand{\theHsection}{supplement.\arabic{section}}
\pdfbookmark[0]{Supplemental Material}{supplement}
\raggedbottom
\setlength{\textwidth}{6.64in}
\setlength{\oddsidemargin}{-.07in}
\setlength{\evensidemargin}{-.07in}
\setlength{\columnwidth}{\textwidth}
\setlength{\linewidth}{\textwidth}
\setlength{\hsize}{\textwidth}
\setlength{\parindent}{13.7pt}
\setlength{\parskip}{2.5pt}
\setlength{\emergencystretch}{1.5em}
\fontsize{10.5pt}{13pt}\selectfont

\makeatletter
\def\ps@smhead{%
  \def\@oddhead{\vbox{\hbox to\textwidth{\footnotesize
    \textit{Higher-Spin Holography from $n$-gon Triangulation}\hfil
    Supplemental Material}\vskip4pt\hrule height .35pt}}%
  \let\@evenhead\@oddhead
  \def\@oddfoot{\hfil\small\thepage\hfil}%
  \let\@evenfoot\@oddfoot}
\makeatother
\pagestyle{smhead}
\newcommand{\smsection}[1]{%
  \par\Needspace{8\baselineskip}\addvspace{18pt}\refstepcounter{section}%
  \addcontentsline{toc}{section}{\thesection\space #1}%
  \noindent{\fontsize{14.4pt}{18pt}\selectfont\bfseries
    \thesection\quad #1\par}\nobreak\smallskip\noindent\ignorespaces}
\newcommand{\secstart}[1]{\smsection{#1}}
\newcommand{\cont}[1]{\par\Needspace{5\baselineskip}\addvspace{12pt}\noindent
  {\fontsize{12pt}{14pt}\selectfont\bfseries #1\par}\nobreak
  \smallskip\noindent\ignorespaces}
\newcommand{\sub}[1]{\par\addvspace{6pt}\noindent\textbf{#1}\quad\ignorespaces}

\begin{center}
{\small\scshape Supplemental Material for}\\[4pt]
{\Large\bfseries Higher-Spin Holography from $n$-gon Triangulation}\\[8pt]
Yu-tin Huang,\quad Chia-Kai Kuo,\quad Yohan Liu,\quad and Jiajie Mei
\end{center}

\setlength{\parskip}{2pt}
\setlength{\abovedisplayskip}{6pt plus 2pt minus 2pt}
\setlength{\belowdisplayskip}{6pt plus 2pt minus 2pt}
\setlength{\abovedisplayshortskip}{2pt plus 2pt}
\setlength{\belowdisplayshortskip}{4pt plus 2pt minus 2pt}

\secstart{Why an energy flip cuts two propagators}\label{poleSM}

Let $q_A=q$ and $q_B=q-\bP$ be the momenta entering the two
complementary arcs. Keep all uncut propagators and any fixed-spin
numerator in $F$ and consider
\begin{equation}
 I_F(P)=\int\frac{\dd^3q}{(2\pi)^3}
 \frac{F(q)}{q^2(q-\bP)^2},\qquad P^2=\bP^2 .
 \label{flipintegral}
\end{equation}
To implement $P\to-P$, continue $P^2$ once around zero, returning the
momentum vectors to their initial values with all other energy roots
on their original sheets. The integrand returns to itself, but the
loop contour need not. At generic kinematics we can isolate the pinch
of the two displayed propagators without crossing a pole of $F$.
The contour difference is then fixed by the two residues~\cite{ABDG}.

\sub{The first propagator.}
Continue to a Lorentzian frame with $q^\pm=(q^0\pm q^1)/\sqrt2$ and
$q^2=2q^+q^--q_\perp^2$. Take
$P_{\rm L}=(P^+,-P^2/(2P^+),0)$ in $(+,-,\perp)$ coordinates, with
$P^+>0$ fixed. Thus $P_{\rm L}^2=-P^2$ and $P_{\rm L}$ is
single-valued in $P^2$. With $q^+=xP^+$ the inverse propagators are
\[
 q_A^2=2xP^+q^--q_\perp^2,\qquad
 q_B^2=(q-P_{\rm L})^2=2(x-1)P^+\left(q^-+\frac{P^2}{2P^+}\right)-q_\perp^2 .
\]
Only for $0<x<1$ do the two Feynman poles lie on opposite sides of the $q^-$ contour,
\begin{equation}
 q^-=\frac{q_\perp^2}{2xP^+}-\ii0,\qquad
 q^-=-\frac{P^2}{2P^+}-\frac{q_\perp^2}{2(1-x)P^+}+\ii0 .
 \label{movingpoles}
\end{equation}
Taking the first residue sets $q_A^2=0$. Denote the continued
$F$ at this pole by $\widehat F(x,q_\perp)$. The other denominator
and the residue are
\begin{equation}
 \left.q_B^2\right|_{q_A^2=0}=-\frac{q_\perp^2+P^2x(1-x)}{x},\qquad
 \Res_{q_A^2=0}\frac{F\,\dd q^-}{q_A^2q_B^2}
 =-\frac{\widehat F(x,q_\perp)}{2P^+[q_\perp^2+P^2x(1-x)]}.
 \label{firstprop}
\end{equation}

\sub{The second propagator.}
Write $a=P\sqrt{x(1-x)}$. The clockwise $q^-$ contour with measure
$\dd q^-/(2\pi\ii)$ and $\dd q^+=P^+\dd x$ gives
\begin{equation}
 \Delta_P I_F=\frac{1}{8\pi^2}\int_0^1\dd x
 \left(\int_{\mathcal C_P}-\int_{\mathcal C_{-P}}\right)
 \frac{\widehat F(x,q_\perp)\,\dd q_\perp}{q_\perp^2+a^2}.
 \label{flipcontour}
\end{equation}
Initially $\mathcal C_P$ runs along the real $q_\perp$ axis.
As $P$ rotates through $\pi$, the poles $q_\perp=\pm\ii a$ exchange
places and the contour deforms around them. Subtracting the transported
contour $\mathcal C_{-P}$ leaves oppositely oriented circles around
the two poles. Their residues have opposite signs, so the contributions add,
\begin{equation}
 \left(\int_{\mathcal C_P}-\int_{\mathcal C_{-P}}\right)
 \frac{\widehat F(x,q_\perp)\,\dd q_\perp}{q_\perp^2+a^2}
 =\frac{\pi}{a}\big[\widehat F(x,\ii a)+\widehat F(x,-\ii a)\big].
 \label{secondprop}
\end{equation}
By Eq.~\eqref{firstprop} both residues impose $q_B^2=0$.
All uncut factors remain in $\widehat F$.

\sub{The cut contour.}
Setting $x=(1+\cos\theta)/2$ joins the two branches into a circle.
Returning to Euclidean kinematics with $t=e^{\ii\theta}$ gives
\begin{equation}
 \Delta_P I_F
 =\frac{1}{8\pi P}\int_0^1\frac{\dd x}{\sqrt{x(1-x)}}
 \big[\widehat F(x,\ii a)+\widehat F(x,-\ii a)\big]
 =\frac1{4P}\oint_\gamma\frac{\dd t}{2\pi\ii t}\,F(q(t)).
 \label{flipresult}
\end{equation}
Here $q(t)$ parametrizes the conic of Sec.~II.A. We start with the
counterclockwise unit circle where it separates the two sets of
uncut poles and transport $\gamma$ with the kinematics.
For $F=1$ we recover $1/(4P)$, twice the bubble integral $1/(8P)$.

\secstart{Ordered arcs and single-cut sewing}\label{curr}

\sub{Fixed cyclic order.}
The diagonal $A|B$ occurs in $I_n^\alpha$ only if each block is
consecutive in $\alpha$. In this case the uncut factors in
Eq.~\eqref{flipintegral} are
$F(q)=\Pi_A^\alpha(q)\Pi_B^\alpha(q-\bP)$.
Writing $\Pi_X^\alpha(t)=\Pi_X^\alpha(q_X(t))$, we obtain
\begin{equation}
 \begin{aligned}
 \Delta_P I_n^\alpha
 &=\frac{1}{4P}\oint_\gamma\frac{\dd t}{2\pi\ii t}
    \Pi_A^\alpha(t)\Pi_B^\alpha(t)\\
 &=\frac{1}{4P}\sum_{h\in\mathbb Z}
   \left(\oint_\gamma\frac{\dd t}{2\pi\ii t}\,t^h\Pi_A^\alpha(t)\right)
   \left(\oint_\gamma\frac{\dd t'}{2\pi\ii t'}\,(t')^{-h}
      \Pi_B^\alpha(t')\right).
 \end{aligned}
 \label{ordsewSM}
\end{equation}
The second line extracts the constant term of the product in a common
Laurent annulus. For an uncut propagator $1/(q(t)-\mathbf r)^2$,
the unit circle separates its two poles when
$\mathbf r\cdot(\mathbf r-\bP)>0$ for generic real momenta.
We start where this holds for all uncut propagators. Elsewhere the
identity is defined by analytic continuation from this region.

\sub{Reversal and the current normalization.}
Reversing the legs of $X=(i_1,\ldots,i_m)$ in Eq.~\eqref{triplecut} gives
\begin{equation}
 \prod_{j=1}^{m-1}\frac{1}{(q_X(t)-\sum_{r=1}^{j}\bk_{i_{m+1-r}})^2}
 =\Pi_X^\alpha(\bP_X-q_X(t))=\Pi_X^\alpha(q_X(-t)).
\end{equation}
Summing independently over the orders of $A$ and $B$ removes all odd
modes on each arc. Simultaneous reversal counts each unoriented polygon
twice, so the coefficient $1/(4P)$ in Eq.~\eqref{ordsewSM} becomes
$1/(8P)$ in Eq.~\eqref{singlecutmain}.

For the current in Eq.~\eqref{currentloop}, take
$F(q)=(\epsilon\cdot q)^J\Pi_X(q)/2$ in Eq.~\eqref{flipresult} with
$\bP$ replaced by $\bP_X$. This gives Eq.~\eqref{eq:current-mode}
after helicity projection. The $1/2$ in Eq.~\eqref{currentloop} again
identifies the two orientations of the loop. The two-point function
stripped of $N/2$ is odd in $P$, so it is half of its energy difference. Opposite helicities in the same transverse frame give
\begin{equation}
 \mathcal P_J(P)=\frac1{8P}\oint_\gamma\frac{\dd t}{2\pi\ii t}
 \left(\frac{\ii P}{\sqrt8}\,t\right)^J
 \left(\frac{\ii P}{\sqrt8}\,t^{-1}\right)^J
 =\frac{(-P^2/8)^J}{8P}.
 \label{spinmetric}
\end{equation}
At fixed spin we use analytic regularization. Local polynomial terms
drop out of the energy difference. Dividing two current moments by
$\mathcal P_J(P)$ leaves $1/(8P)$ per helicity pair, the coefficient
in Eq.~\eqref{singlecutmain}.

\sub{The spin-one constraint.}
Allow constant weights $w_\alpha$ in Eq.~\eqref{polygon} for $n\ge4$.
In position space each polygon gives, up to a common normalization,
$G_\alpha=\prod_{\{a,b\}\in E(\alpha)}g_{ab}$ with $g_{ab}=1/|x_a-x_b|$
and $E(\alpha)$ the unoriented edges of the cycle. Set
$x_i=y+r/2$, $x_j=y-r/2$ and $g_{ya}=1/|y-x_a|$. Only adjacent $i,j$ contribute a term
proportional to $r/|r|$ at order $|r|^0$. Fusing their edge gives a
cycle $\beta$ with neighbors $a,b$ of $y$. Its two parents
$\alpha_\pm$ contain $(a,i,j,b)$ and $(a,j,i,b)$, respectively, so
\begin{equation}
 G_{\alpha_\pm}=\frac{G_\beta}{|r|}
 \left[1\pm\frac12 r\cdot\nabla_y\log\frac{g_{ya}}{g_{yb}}+O(|r|^2)\right].
\end{equation}
At the midpoint the first scalar descendant drops out for equal
external dimensions. Absence of spin one therefore requires
\begin{equation}
 \sum_\beta (w_{\alpha_+}-w_{\alpha_-})G_\beta\,
 \nabla_y\log\frac{g_{ya}}{g_{yb}}=0 .
 \label{vectorzeroSM}
\end{equation}
In complexified position space, circling a generic zero of one squared
distance changes the sign of precisely the cycles containing that
edge. The logarithmic derivatives are rational and single-valued.
Taking successive differences for all edges of a chosen cycle isolates
it, since all cycles have the same number of edges. Thus
$w_{\alpha_+}=w_{\alpha_-}$ for every adjacent exchange.

\secstart{Uniqueness of the higher-spin exchange kernel}\label{hsbootstrap}

\sub{The exchange kernel.}
We allow arbitrary triangle coefficients rational in momentum scalar
products and vary the couplings $g_J$ in the free-boson three-point
structures. In Eq.~\eqref{eq:cosmological-single-cut} the scalar occurs
once and each positive even spin contributes two helicities. With $g_0^2=1$,
\begin{equation}
 \mathcal K(z)=1+2\sum_{m=1}^{\infty}g_{2m}^2 z^m .
 \label{hsseries}
\end{equation}
At $\phi=0$, Eq.~\eqref{eq: zsDef1} gives
$2\mathcal K((ab)^{-2})=4sR^2\Delta_s C_4$.
The two scalar triangles contributing to Eq.~\eqref{hsconsistency}
are proportional to $1/[s(1+a^2)]$ and $1/[s(1+b^2)]$.
At fixed $a$ the right-hand side is rational in $b$ and even under
$b\to-b$, which exchanges legs $3$ and $4$. Thus it is rational in
$b^2$, and $\mathcal K(z)$ is rational in $z$.

\sub{The crossed channels.}
For $P=P_{ij}=P_{kl}$, measure azimuths $\varphi_i,\varphi_k$ about
$\bP_{ij}$ in a common frame. The $t^J$ moment in Eq.~\eqref{eq:current-mode}
selects the root $t=\ii e^{\ii\varphi_i}\cot(\theta_{ij}/2)$ of
$(q(t)-\bk_i)^2=0$, where $\theta_{ij}$ is the angle between
$\bk_i$ and $\bk_j$. Sewing to the opposite helicity gives
\begin{equation}
 z_P=e^{2\ii(\varphi_i-\varphi_k)}
 \frac{k_i k_j+\bk_i\cdot\bk_j}{k_i k_j-\bk_i\cdot\bk_j}
 \frac{k_k k_l+\bk_k\cdot\bk_l}{k_k k_l-\bk_k\cdot\bk_l}.
 \label{hsangular}
\end{equation}
For $u=P_{13}$ in Eq.~\eqref{hsfamily}, the transverse projections of
$\bk_1,\bk_2$ have components $(1,\mp ab\sin\phi/u)$ in the frame
$(\hat{\mathbf z},\hat{\bP}_{13}\times\hat{\mathbf z})$.
Exchanging $3$ and $4$ gives $t=P_{14}$. Writing $r=ab$, we find
\begin{equation}
 z_u=\left(\frac{u-\ii r\sin\phi}{R+1-r\cos\phi}\right)^4,\qquad
 z_t=\left(\frac{t+\ii r\sin\phi}{R+1+r\cos\phi}\right)^4 .
 \label{hscrossed}
\end{equation}

\sub{Location of the pole.}
Suppose $\mathcal K$ has a pole at $x\ne0$. Fix $r=|x|^{-1/2}$
and $2\phi=\arg x$. Varying $a/b\ne1$ keeps $z_s=x$ and sweeps out
$R>1+r$ since $R^2=(1+r)^2+(a-b)^2$. For each such $R$ one can approach
$x$ in a direction along which $2\operatorname{Re}\mathcal K(z_s)$
diverges. Regularity of Eq.~\eqref{fourreconstruction} then requires
$z_u$ or $z_t$ to reach a pole, possibly different from $x$.
Since the pole set is finite and the crossed arguments are analytic
in $R$, one of them must be constant on an interval.

For $\sin\phi\ne0$ the imaginary parts of both fourth roots in
Eq.~\eqref{hscrossed} vary with $R$. Up to $3\leftrightarrow4$ this
leaves $\phi=0$, where
\begin{equation}
 z_u=\left(\frac{R-1+r}{R+1-r}\right)^2,\qquad
 z_t=\left(\frac{R-1-r}{R+1+r}\right)^2 .
\end{equation}
Only $z_u$ can be independent of $R$, and only at $r=1$.
Thus $z_s=z_u=1$ for every $a/b\ne1$ on this locus.

\sub{Order of the pole.}
Fix $a\ne1$ and set $\delta=r-1$. Near $\delta=\phi=0$,
\begin{equation}
 z_s-1=-2(\delta-\ii\phi)+O(\delta^2+\phi^2),\qquad
 z_u-1=\frac4u(\delta-\ii\phi)+O(\delta^2+\phi^2).
 \label{hslopes}
\end{equation}
Thus $(z_u-1)/(z_s-1)\to-s/u$, so the simple poles in
$\mathcal K(z_s)/s$ and $\mathcal K(z_u)/u$ cancel. For a pole of order
$p$, cancellation of the leading divergence at $\phi=0$ requires
$1+(-1)^p(u/s)^{p-1}=0$. At $r=1$ we have $u/s=(a+1/a)/2>1$,
so only $p=1$ is possible.

\sub{Spin-four charge.}
For null $\epsilon$ the charge multiplies the cut modes by
$(\epsilon\cdot q(t))^3+[\epsilon\cdot(\bP-q(t))]^3$.
The odd powers of $t$ cancel, leaving only $1,t^{\pm2}$.
Charge conservation requires the diagonal sewing weights $g_{|h|}^2$
to commute with this action. Since it mixes $t^h$ with $t^{h\pm2}$
for generic $\epsilon$, we obtain $g_{J+2}^2=g_J^2$.

\secstart{The two cut solutions at a diagonal}\label{diagsol}

We prove Eq.~\eqref{triangleparameters}, and with it Eq.~\eqref{spinortower}. Let the diagonal $e$ carry $\bP=\bP_a+\bP_b=-(\bP_c+\bP_d)$ and signed energy $E_e$,
with spinors $\la_I,\bla_I$. A null $q$ has $(q\cdot\boldsymbol\sigma)\varepsilon=\rho\rho^t$. Imposing also
$(q-\bP)^2=0$ gives $\rho=\alpha\la_I+\beta\bla_I$ with $\alpha\beta=1/4$, so that
\begin{equation}
 (q\cdot\boldsymbol\sigma)\varepsilon=\tfrac12(\bP\cdot\boldsymbol\sigma)\varepsilon
 +x\,\bla_I\bla_I^t+\frac1{16x}\,\la_I\la_I^t,\qquad x=\beta^2 .
 \label{spinorconic}
\end{equation}
Contracting $\la_a\bla_a^t+\la_b\bla_b^t-\la_I\bla_I^t=(e_a+e_b-E_e)\varepsilon$ and
$\la_c\bla_c^t+\la_d\bla_d^t+\la_I\bla_I^t=(e_c+e_d+E_e)\varepsilon$ with the spinors,
the remaining conditions of the two triangles become
\begin{equation}
 \begin{aligned}
 (q-\bP_a)^2&=\tfrac12(e_a^2+e_b^2-E_e^2)+\frac x{w_L}\big[(e_a-e_b)^2-E_e^2\big]
 +\frac{w_L}{16x}\big[(e_a+e_b)^2-E_e^2\big],\\
 (q-\bP-\bP_c)^2&=\tfrac12(e_c^2+e_d^2-E_e^2)-\frac1{16xw_R}\big[(e_c-e_d)^2-E_e^2\big]
 -xw_R\big[(e_c+e_d)^2-E_e^2\big],
 \end{aligned}
 \label{conicquadratics}
\end{equation}
where $w_L$ and $w_R$ are the two factors of $w_e=w_Lw_R$, one for each triangle,
\begin{equation}
 w_L=\frac{\langle aI\rangle\langle bI\rangle}{(e_a+e_b-E_e)\langle ab\rangle},\qquad
 w_R=\frac{[cI][dI]}{(e_c+e_d+E_e)[cd]} .
 \label{LRfactors}
\end{equation}
They vanish at
\begin{equation}
 x_{ab}=-\frac{w_L}4,\qquad x_{cd}=\frac1{4w_R},\qquad \frac{x_{ab}}{x_{cd}}=-w_e ,
 \label{diagroots}
\end{equation}
and there $x\partial_x(q-\bP_a)^2=e_ae_b$ and $x\partial_x(q-\bP-\bP_c)^2=-e_ce_d$.
Reversing one of the external signs gives the other root.

It remains to relate $x$ to $t$. For the arc $X=ab$, choose $\epsilon_-$ and $\epsilon_+$ in Eq.~\eqref{eq: defqt}
along $\bla_I\bla_I^t$ and $\la_I\la_I^t$ at $\eta_e=+1$, so $x\propto t$. Reversing $E_e$ exchanges $\la_I$ and $\bla_I$,
hence $x\propto t^{\eta_e}$. For $X=cd$ the momentum of the arc is $-\bP$, which exchanges $\epsilon_\pm$, and
$x\propto t^{-\eta_e}$. For $X=ab$ we normalize the spinors so that $4x=2\ii E_e\,t^{\eta_e}$, and Eq.~\eqref{diagroots} becomes
Eq.~\eqref{triangleparameters}. In both cases $w_e=-(t_*/t_0)^{\eta_e}$, and the derivatives give
$t_*\partial_t(\cdots)^2|_{t_*}=\eta_e e_ae_b$ or $\eta_e e_ce_d$. Comparing with $\chi_vP_UP_V$ gives
$\chi_v=\eta_X\eta_U\eta_V$, the first relation in Eq.~\eqref{marks}.

\secstart{Kinematic localization of the path matrix}\label{localsew}

This section shows that $C\Omega\Lambda=0$ fixes the route parameters of the path matrix,
Eq.~\eqref{pathmatrix}. As in the Letter, we fix the cyclic order $\alpha$ and number
its legs $1,\ldots,n$ consecutively. This convention also applies in Sec.~\ref{local}.
In the chart $C=(I_n\mid c)$, called the positive chart below, we have $C\Omega\Lambda=\bla+c\la$.
The route parameters $t_f$ are distinct from the
coordinate $t$ on the cut conic.
The $2n-3$ constraints left by momentum conservation in $\delta^{2n}(C\Omega\Lambda)$ fix the
$2n-3$ parameters of $c(\mathbf t)$. We derive the kinematic value $-t_e^2=w_e$ and the
exchange factor $1/(2E_e)=\eta_e/(2P_e)$ from the integral over $\bigwedge_f\dd t_f$.
Section~\ref{local} shows how the poles reduce the integral over $c$ to this one.
We first take positive external energies.

\cont{1. Gluing of path matrices}
Consider a vertex with two adjacent external legs $i,j$, $i$ preceding $j$ in the
planar order, joined to the rest of the tree by the edge $e$. We call this vertex a cherry.
For the cherry $(n,1)$ place leg $1$ after leg $n$, which only reverses the sign of $t_1$.
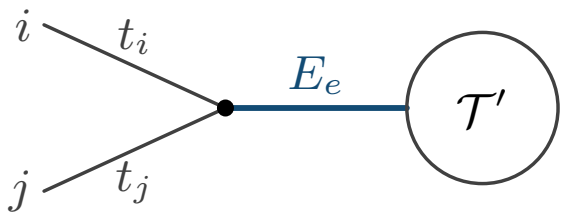
\begin{center}
\begin{tikzpicture}[x=1cm,y=1cm,line cap=round,
 every node/.style={font=\small,inner sep=2pt}]
 \draw[black!75,line width=.65pt]
 (-1.2,.55) node[left]{$i$}--node[above]{$t_i$}(0,0)
 --node[below]{$t_j$}(-1.2,-.55) node[left]{$j$};
 \draw[blueink,line width=1.1pt] (0,0)--node[above]{$E_e$}(1.2,0);
 \draw[black!75,line width=.65pt] (1.7,0) circle (.5);
 \node at (1.7,0) {$\cT'$}; \fill (0,0) circle (1.6pt);
\end{tikzpicture}
\end{center}
Cutting $e$ gives two smaller trees. The first is the tree $\cT'$ without the cherry,
in which $e$ becomes an external leg with parameter $t_e$. Let $c'$ be
its path matrix. The second is the cherry itself, a three-point tree with
parameters $t_i,t_j$ on its legs and $1$ on its third leg $\bar e$,
\begin{equation}
 \boxed{c^{(3)}=\begin{pmatrix}0&-t_it_j&-t_i\\t_it_j&0&-t_j\\
 t_i&t_j&0\end{pmatrix}.}
 \label{newgjmain}
\end{equation}
Every path from $i$ or $j$ to another leg passes through $e$. The path
products therefore factorize. For $X,Y\neq i,j$,
\begin{equation}
 c_{iX}=-c^{(3)}_{i\bar e}\,c'_{eX},\quad
 c_{Xi}=-c'_{Xe}\,c^{(3)}_{i\bar e},\quad
 c_{XY}=c'_{XY},
 \label{pathglue}
\end{equation}
and similarly for $j$. We now insert this in the rows
$C\Omega\Lambda=\bla+c\la$. For $C_{n-1}=(I_{n-1}\mid c')$ give leg $e$
arbitrary spinors $\la_e,\bla_e$. For $C^{(3)}=(I_3\mid c^{(3)})$
take $\la_{\bar e}=\bla_e$ and $\bla_{\bar e}=-\la_e$, with
the same energy and reversed momentum. Adding and subtracting
$t_i\bla_e$ in row $i$ and $c'_{Xe}\la_e$ in row $X$ gives
\begin{equation}
 \begin{aligned}
 (C\Omega\Lambda)_i&=(C^{(3)}\Omega\Lambda^{(3)})_i
 +t_i\,(C_{n-1}\Omega\Lambda_{n-1})_e,\\
 (C\Omega\Lambda)_X&=(C_{n-1}\Omega\Lambda_{n-1})_X
 +c'_{Xe}\,(C^{(3)}\Omega\Lambda^{(3)})_{\bar e},
 \end{aligned}
 \label{rowglue}
\end{equation}
where row $j$ is as row $i$ with $t_i\to t_j$. The mixed terms vanish
when $\la_e$ and $\bla_e$ are fixed by the rows $\bar e$ and $e$,
\begin{equation}
 \la_e=t_i\la_i+t_j\la_j,\qquad \bla_e=-\sum_Xc'_{eX}\la_X .
 \label{exchangedspinors}
\end{equation}
Imposing these two definitions with delta functions, we obtain
\begin{equation}
 \boxed{\begin{aligned}
 \delta^{2n}(C\Omega\Lambda)=\int&\dd^2\la_e\,\dd^2\bla_e\;
 \delta^{6}(C^{(3)}\Omega\Lambda^{(3)})\\[-2pt]
 &\times\delta^{2(n-1)}(C_{n-1}\Omega\Lambda_{n-1}) .
 \end{aligned}}
 \label{fusionfactor}
\end{equation}

\cont{2. Integrating the cherries}
\sub{One cherry.}
Use Eq.~\eqref{fusionfactor} in the integral over the route parameters. The six variables $t_i,t_j,\la_e,\bla_e$
are fixed by the first relation of
Eq.~\eqref{exchangedspinors} and
\begin{equation}
 \bla_i=t_it_j\la_j+t_i\bla_e,\qquad
 \bla_j=-t_it_j\la_i+t_j\bla_e .
 \label{cherryrows}
\end{equation}
Contracting both with $\la_i,\la_j$ and using
$\langle\la_a,\bla_a\rangle=2e_a$, $\langle\la_e,\bla_e\rangle=2E_e$,
the solution and its Jacobian are
\begin{equation}
 \boxed{\begin{gathered}
 t_i=\frac{\langle ej\rangle}{\langle ij\rangle},\qquad
 t_j=\frac{\langle ie\rangle}{\langle ij\rangle},\qquad
 \langle ie\rangle\langle ej\rangle=(e_i+e_j-E_e)\langle ij\rangle,\\
 \det\frac{\partial(C^{(3)}\Omega\Lambda^{(3)})}
 {\partial(t_i,t_j,\la_e,\bla_e)}=-(2t_it_j)(2\eta_eP_e).
 \end{gathered}}
 \label{newjacmain}
\end{equation}
The leg $e$ carries the momentum $\bP_i+\bP_j$ and the
signed energy $E_e=\eta_eP_e$. The two solutions are its spinors $\la_e,\bla_e$ at
$\eta_e=\pm1$. The spinor factorization in Sec.~II.C of the Letter
determines them up to a little-group rescaling. The last relation in the first line of
Eq.~\eqref{newjacmain} fixes this rescaling up to a sign, which reverses $t_i,t_j$ and $t_e$
and leaves $c$ unchanged.

\sub{The whole tree.}
Every step supplies $(2t_it_j)^{-1}(2\eta_eP_e)^{-1}$ and makes $e$ an external leg
of the next one. We repeat it until three points remain. The step that cuts $e$
fixes $t_i,t_j$, with $t_it_j\langle ij\rangle=e_i+e_j-E_e$, and leaves $t_e$ free.
The parameter $t_e$ is fixed in the later step in which $e$ is a leg. With $r,s$ the
other two legs there, in cyclic order $e,r,s$, the rows $\bla=-c\la$ and
$\langle\la_a,\bla_a\rangle=2e_a$ give $[er]=t_et_r(E_e+e_r+e_s)$, and likewise for
$[es]$ and $[rs]$. Inserting $t_i,t_j$ from Eq.~\eqref{newjacmain}, we obtain
\begin{equation}
 \boxed{\displaystyle
 t_e^2=\frac{t_it_j\langle ij\rangle}{e_i+e_j-E_e}\,
 \frac{[re][se]}{(E_e+e_r+e_s)[rs]}
 =-\frac{\langle ie\rangle\langle je\rangle}{(e_i+e_j-E_e)\langle ij\rangle}\,
 \frac{[re][se]}{(E_e+e_r+e_s)[rs]}=-w_e .}
 \label{ratio}
\end{equation}
The last step is Eq.~\eqref{spinortower} with $(a,b|c,d)=(i,j|r,s)$ and $\la_I=\la_e$, $\bla_I=\bla_e$.
It does not depend on the normalization of the spinors.
Every internal edge is cut once and later becomes a leg, so this holds for all
edges.

Each parameter is integrated once. For the final three legs the
change from $(t_1,t_2,t_3)$ to $(c_{12},c_{13},c_{23})$ has
Jacobian $2t_1t_2t_3$. The remaining linear equations impose
momentum conservation. We fix the overall constant of
$\delta^{2n}(C\Omega\Lambda)$ in Eq.~\eqref{OGansatz} so
that integration over those three independent $c_{ab}$ gives
$\delta^3(\bP_{\rm tot})$. With this convention Eq.~\eqref{OGansatz} reproduces $8k_1k_2k_3 C_3=1$.
At fixed signs $\boldsymbol\eta$ the integral of $\delta^{2n}(C\Omega\Lambda)$ over $\bigwedge_f\dd t_f$ therefore
sets $\mathbf t=\mathbf t^*$ and supplies $\delta^3(\bP_{\rm tot})$, the factor
$\prod_e1/(2E_e)$ and a remaining factor $1/(2^{n-2}\prod_ft_f)$. The last one is
canceled by the residue in Sec.~\ref{local}.

\secstart{Pole conditions and the common integrand}\label{local}

It remains to localize $c$ on the path matrix.
Orthogonality alone leaves $n(n-1)/2$ degrees of freedom, more
than the $2n-3$ that $C\Omega\Lambda=0$ can fix once momentum conservation is
stripped. The poles of the integrand remove the excess, and the contour
encircles them. The localization thus takes two steps,
\begin{equation}
 \boxed{
 c_{ab}\ \xrightarrow{\ \text{pole localization}\ }\
 c_{ab}(\mathbf t)=-\!\!\prod_{f\in\operatorname{path}_{\cT}(a,b)}\!t_f\quad(a<b),
 \qquad
 \mathbf t\ \xrightarrow{\ \text{kinematic localization}\ }\ \mathbf t^* .}
 \label{twosteps}
\end{equation}
The first step involves no kinematics and hence no choice of the signs $\eta_e$.
The second step was carried out in Sec.~\ref{localsew}. We now derive the first.

\cont{1. The sufficient condition of the path matrix}
Each internal edge splits the legs into two groups, $X$ and $X^c$,
attached to its two ends. Every path between the groups passes through
this edge, so the products in Eq.~\eqref{pathmatrix} factor into contributions from either side, and
Eq.~\eqref{pathrank} holds on a path matrix for $i_1,i_2\in X$ and $j_1,j_2\in X^c$.

Conversely, let Eq.~\eqref{pathrank} hold for every internal edge on the open set
$\mathbb T=\{C=(I_n\mid c):c^t=-c,\ c_{ab}\ne0\text{ for }a\ne b\}$.
Let legs $i$ and $j=i+1$ form a cherry.
The ratio $c_{jX}/c_{iX}$ is then the same for all $X\ne i,j$.
Setting it to $t_j/t_i$ with $c_{ij}=-t_it_j$ and removing leg $j$ leaves a matrix that
satisfies the conditions of the smaller tree. By induction $c$ is a path matrix
$c(\mathbf t)$, so the condition is sufficient.
Changing the signs on the three edges incident to any
vertex leaves every path unchanged. We choose one local lift and
count no extra multiplicity for these signs.

\begin{figure}[ht]
\centering
\begin{tikzpicture}[x=0.86cm,y=0.86cm,
 line cap=round,line join=round,
 tr/.style={black!72,line width=.65pt},
 hi/.style={blueink,line width=1.15pt},
 eh/.style={clay,line width=1.35pt},
 vert/.style={circle,fill=black,inner sep=1.5pt},
 leaf/.style={circle,fill=black,inner sep=1.25pt},
 every node/.style={font=\small}]
 \begin{scope}
  \coordinate (u) at (-1.5,0);
  \coordinate (v) at (0,0);
  \coordinate (w) at (1.5,0);
  \coordinate (i) at (-2.4,.63);
  \coordinate (ip) at (-2.4,-.63);
  \coordinate (j) at (0,.72);
  \coordinate (h) at (2.4,.63);
  \coordinate (k) at (2.4,-.63);
  \draw[tr] (i)--(u)--(ip) (h)--(w)--(k) (v)--(j);
  \draw[hi] (u)--(v)--(w);
  \node[vert] at (u) {}; \node[vert] at (v) {};
  \node[vert] at (w) {};
  \node[leaf,label=left:{$v_1$}] at (i) {};
  \node[leaf,label=left:{$\tilde v_1$}] at (ip) {};
  \node[leaf,label=right:{$v_2$}] at (j) {};
  \node[leaf,label=right:{$v'_1$}] at (h) {};
  \node[leaf,label=right:{$v'_2$}] at (k) {};
  \node[below] at (-1.5,-.04) {$u$};
  \node[below] at (0,-.04) {$v$};
  \node[below] at (1.5,-.04) {$v'$};
  \node[anchor=west] at (-2.7,1.15) {(a)};
  \node at (0,-1.32) {$\{u,v'\}:\quad Q_{v_1\tilde v_1|v'_1v'_2}=1$};
 \end{scope}
 \begin{scope}[xshift=6.9cm]
  \coordinate (u) at (-1.5,0);
  \coordinate (v) at (0,0);
  \coordinate (w) at (1.5,0);
  \coordinate (i) at (-2.4,.63);
  \coordinate (ip) at (-2.4,-.63);
  \coordinate (j) at (0,.72);
  \coordinate (h) at (2.4,.63);
  \coordinate (k) at (2.4,-.63);
  \draw[tr] (h)--(w)--(k) (v)--(j);
  \draw[eh] (v)--(u)--(i);
  \draw[eh,dashed] (u)--(ip);
  \draw[hi] (v)--(w);
  \node[vert] at (u) {}; \node[vert] at (v) {};
  \node[vert] at (w) {};
  \node[leaf,label=left:{$v_1$}] at (i) {};
  \node[leaf,label=left:{$\tilde v_1$}] at (ip) {};
  \node[leaf,label=right:{$v_2$}] at (j) {};
  \node[leaf,label=right:{$v'_1$}] at (h) {};
  \node[leaf,label=right:{$v'_2$}] at (k) {};
  \node[below] at (-1.5,-.04) {$u$};
  \node[below] at (0,-.04) {$v$};
  \node[below] at (1.5,-.04) {$v'$};
  \node[anchor=west] at (-2.7,1.15) {(b)};
  \node at (0,-1.32)
   {$\{v,v'\}:\quad Q_{v_1v_2|v'_1v'_2}=Q_{v_1\tilde v_1|v'_1v'_2}\,Q_{\tilde v_1v_2|v'_1v'_2}=Q_{\tilde v_1v_2|v'_1v'_2}$};
 \end{scope}
\end{tikzpicture}%
\caption{Vertex pairing from the outside inward, on a five-point tree. The thick line marks the path between the paired vertices.
(a) For the outer pair $\{u,v'\}$ every outward branch is a single leg,
so there is one condition.
(b) For the inner pair $\{v,v'\}$ the branch through $u$ (orange) can be
represented by $v_1$ or $\tilde v_1$. The two choices differ by the cross-ratio of
(a), Eq.~\eqref{Qfactor}, which is already one, so one of them suffices.}
\label{fig:completeness}
\end{figure}
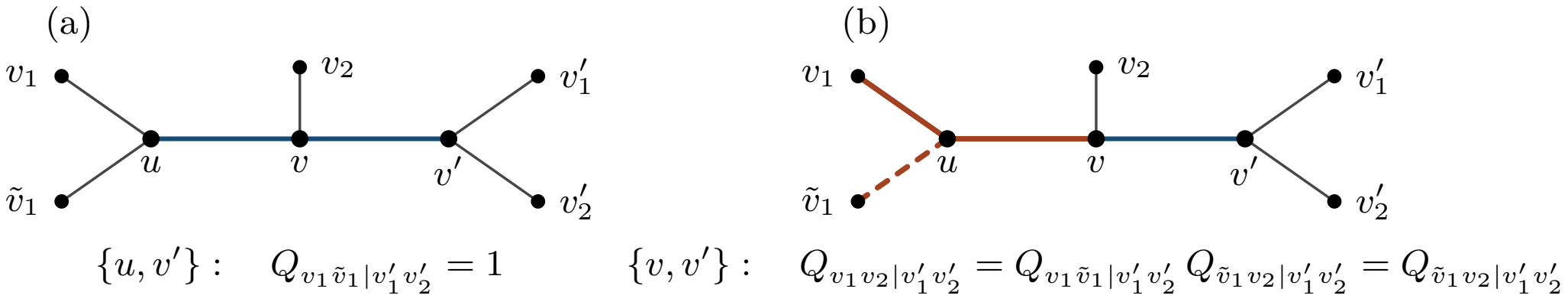

\cont{2. One condition for each vertex pair}
Many of the conditions in Eq.~\eqref{pathrank} overlap. We sort them by pairs of internal vertices.
For each vertex pair $v,v'$ the path between them leaves two
outward branches at each end. Let $\rho$ pick a representative leaf
on each branch, denoted $v_1,v_2$ and $v'_1,v'_2$. The corresponding
minor
\begin{equation}
 S_{vv'}[\rho]=\minor{v_1v_2}{v'_1v'_2}
 =c_{v_1v'_1}c_{v_2v'_2}-c_{v_1v'_2}c_{v_2v'_1}
 \label{vpDN}
\end{equation}
vanishes if and only if
\begin{equation}
 Q_{v_1v_2|v'_1v'_2}\equiv
 \frac{c_{v_1v'_1}c_{v_2v'_2}}{c_{v_1v'_2}c_{v_2v'_1}}=1.
 \label{Qdef}
\end{equation}
To change $v_1$ to $\tilde v_1$ in
the same branch use
\begin{equation}
 Q_{v_1v_2|v'_1v'_2}=
 Q_{v_1\tilde v_1|v'_1v'_2}Q_{\tilde v_1v_2|v'_1v'_2}.
 \label{Qfactor}
\end{equation}
The paths from $v_1$ and $\tilde v_1$ towards $v'$ first meet at a
vertex farther from $v'$ than $v$. Start with the most distant pairs,
where each branch is a single leaf, and proceed inwards. The first
factor on the right is then already one (Fig.~\ref{fig:completeness}). Repeating the argument at
each end proves that any choice of representatives gives the same
locus on $\mathbb T$. Every split minor arises from two such branching
vertices. The argument is triangular in the logarithms of the $Q$'s,
so its Jacobian is a unit up to orientation.

The pole localization therefore takes place on the tree locus
\begin{equation}
 \boxed{
 \mathcal G_{\cT}
 =\{C\in\mathbb T:\operatorname{rk}c_{X,X^c}=1\ \ \forall e\}
 =\{C\in\mathbb T:S_{vv'}[\rho]=0\ \ \forall\{v,v'\}\}}
 \label{treelocus}
\end{equation}
for any choice of $\rho$.

\cont{3. Uncut diagonals of the polygon}
A triangulated polygon gives a useful way of identifying independent
minors. Choose two triangles. Each has a corner opposite the side facing
the other triangle. Joining these corners gives an uncut diagonal, one that
is not part of the triangulation.
Conversely an uncut diagonal determines the first and last triangles
it traverses. This pairs the uncut diagonals with the unordered pairs
of internal vertices of the dual tree. In particular,
\[
 |\mathcal D|-(n-3)=\frac{n(n-3)}2-(n-3)=\binom{n-2}{2}\equiv d_n .
\]
In the cyclic labeling of Sec.~\ref{localsew}, the diagonal $(ij)$ joins
$q_i$ to $q_j$. Choosing the incident sides $(i-1,i)$ and $(j-1,j)$
for $\rho$ gives $S_{vv'}[\rho]=S_{ij}$. With $\mathcal D_{\cT}$ the $n-3$ diagonals of
the triangulation, $\mathcal G_{\cT}$ is thus also the locus $S_{ij}=0$ for all
$(ij)\in\mathcal D\setminus\mathcal D_{\cT}$. This is the pole
condition of Eq.~\eqref{polecondition}, now with one set of functions $S_{ij}$ for all the
trees planar in $\alpha$.

In the column order $(\bar1,\ldots,\bar n,1,\ldots,n)$, let $\bar R$
be the determinant of the barred columns. The replacements in
Eqs.~\eqref{polecondition} and~\eqref{Dij} keep the column positions fixed,
and $\minor{j}{i}$ replaces the single column $\bar j$ by $i$. In the positive chart,
$\bar R=1$, $\minor{j}{i}=c_{ji}=-c_{ij}$ for $i<j$, and for
$(a,b,r,s)=(i-1,i,j-1,j)$ cyclically we have
\begin{equation}
 \begin{aligned}
 T_{ij}&=\minor{ar}{bs}=c_{ab}c_{rs}+c_{as}c_{br},\\
 U_{ij}&=\minor{as}{br}=-c_{ab}c_{rs}+c_{ar}c_{bs},\\
 S_{ij}&=\minor{ab}{rs}=c_{ar}c_{bs}-c_{as}c_{br}.
 \end{aligned}
 \label{diagminors}
\end{equation}
The $c_{ab}c_{rs}$ terms cancel in $T_{ij}+U_{ij}$.

\sub{The sewing kernel.}
For a cut diagonal $e=(ij)$ of the triangulation the paths in
$c_{i-1,j-1}c_{i,j}$ traverse $e$ twice, while those in $c_{i-1,j}c_{i,j-1}$
avoid it. All other path factors cancel in the ratio, so
\begin{equation}
 \frac{c_{i-1,j-1}c_{i,j}}{c_{i-1,j}c_{i,j-1}}=t_e^2,\qquad
 -\frac{T_{ij}+U_{ij}}{S_{ij}}=\mathcal K(t_e^2).
 \label{Kminor}
\end{equation}
With $-t_e^2=w_e$ from Eq.~\eqref{ratio} this gives Eq.~\eqref{sewkernel}.

\cont{4. The residue for one tree}
We normalize the symmetric delta function so that
$\dd\mu_{\rm OG}=\dd C\,\delta^{n(n+1)/2}(C\Omega C^t)=\bigwedge_{a<b}\dd c_{ab}$
in this chart.
Delta functions of complex arguments are understood as residues, so
Jacobians enter without absolute values.

We first work with one tree $\cT$ at a time, with the integrand
\begin{equation}
 \mathcal I_{\cT}[\rho](C)=\frac{N_{\cT}[\rho](C)}{D_{\cT}[\rho](C)}
 \prod_{e\in E_{\rm int}}\frac{-(T_e+U_e)}{S_e},\qquad
 D_{\cT}[\rho]=\prod_{\{v,v'\}\subset V_{\rm int}}S_{vv'}[\rho],
 \label{vpD}
\end{equation}
where $T_e,U_e,S_e$ are the minors of the diagonal $(ij)=e$.
The ratios $-(T_e+U_e)/S_e$ give the kernels by Eq.~\eqref{Kminor}, and
we require the rest to integrate to $\prod_e1/(2E_e)$. The numerator
$N_{\cT}$ provides this normalization.

Taking the residues at the zeros of $D_{\cT}$ completes the first step and leaves
\begin{equation}
 \boxed{
 \int\frac{N_{\cT}}{\mathcal J_{\cT}}\bigwedge_f\dd t_f
 \prod_{e\in E_{\rm int}}\mathcal K(t_e^2)\,
 \delta^{2n}(C\Omega\Lambda)\Big|_{c=c(\mathbf t)},\qquad
 \mathcal J_{\cT}=\det\frac{\partial(S_{vv'},t_f)}{\partial c_{ab}} .}
 \label{newH}
\end{equation}
On $\mathcal G_{\cT}$, for any extension of the $t_f$ off it, the Jacobian is
\begin{equation}
 \mathcal J_{\cT}=s_{\cT}\,\frac{\prod_f t_f}{2^{n-2}}\,
 \frac{\prod_{\{v,v'\}}c_{v_1v'_1}c_{v_2v'_2}}{\prod_{a<b}c_{ab}},
 \label{treejac}
\end{equation}
where $s_{\cT}=\pm1$ is a constant sign fixed by the ordering of $(S_{vv'},t_f)$.
It is finite and nonzero, so the $(S_{vv'},t_f)$ are coordinates near $\mathcal G_{\cT}$.
To derive Eq.~\eqref{treejac}, let $\cT'$ be the tree without leg $j$ of a cherry $(i,j)$ with vertex $u$, and
choose $\rho$ so that $j$ represents no branch with more than one leg. The conditions
$S_{uv'}=c_{iv'_1}c_{jv'_2}-c_{iv'_2}c_{jv'_1}=0$ make $c_{jX}/c_{iX}=t_j/t_i$ the same for all
$X\ne i,j$. Together with $c_{ij}=-t_it_j$ and
$\dd(t_j/t_i)\wedge\dd(t_it_j)=-2(t_j/t_i)\,\dd t_i\wedge\dd t_j$ this gives, up to sign,
\[
 \frac{\mathcal J_{\cT'}}{\mathcal J_{\cT}}
 =2t_j\,\frac{\prod_{X\ne i,j}c_{iX}}{\prod_{v'}c_{iv'_1}c_{iv'_2}},
\]
where leg $i$ of $\cT'$ carries $t_it_e$. Starting from $\mathcal J=1/(2t_1t_2t_3)$ at
three points, we obtain Eq.~\eqref{treejac}. On $\mathcal G_{\cT}$ we have
$\dd S_{vv'}=c_{v_1v'_1}c_{v_2v'_2}\,\dd\log Q_{v_1v_2|v'_1v'_2}$, and the change of
representatives in Sec.~\ref{local}.2 has unit Jacobian in the $\log Q$'s, so Eq.~\eqref{treejac}
holds for any $\rho$.

By Sec.~\ref{localsew}, at fixed signs Eq.~\eqref{newH} equals
\begin{equation}
 \delta^3(\bP_{\rm tot})
 \left[\frac{N_{\cT}/\mathcal J_{\cT}}{2^{n-2}\prod_ft_f}\right]_{\mathbf t^*}
 \prod_{e\in E_{\rm int}}\frac{\mathcal K(-w_e)}{2E_e}.
 \label{newlocmain}
\end{equation}
The constant signs of the Jacobians are absorbed in the orientation of the contour,
so the only sign that depends on the solution is $\prod_e\eta_e$.
Equation~\eqref{newlocmain} is the tree contribution to Eq.~\eqref{orderedtrace} when the bracket is
the constant $s_{\cT}$, which the orientation of the contour absorbs. We therefore require
\begin{equation}
 \boxed{\frac{N_{\cT}}{\mathcal J_{\cT}}
 =s_{\cT}\,2^{n-2}\prod_ft_f\qquad\text{on }\mathcal G_{\cT}.}
 \label{omegatarget}
\end{equation}
By Eq.~\eqref{treejac} this holds precisely when
\begin{equation}
 N_{\cT}[\rho]\,\frac{\prod_{a<b}c_{ab}}{\prod_{\{v,v'\}}c_{v_1v'_1}c_{v_2v'_2}}
 =\prod_f t_f^2\qquad\text{on }\mathcal G_{\cT}.
 \label{newNtarget}
\end{equation}

\cont{5. One integrand for all triangulations}
The integrand found so far refers to one tree. We now show that
a single function has the residues of all trees planar in $\alpha$.

\sub{What is already common.}
Condition~\eqref{newNtarget} applies to any $\rho$. Choose now as representatives
the sides next to the ends of each uncut
diagonal, so that $D_{\cT}[\rho]=\prod_{(ij)\in\mathcal D\setminus\mathcal D_{\cT}}S_{ij}$.
The kernels in Eq.~\eqref{vpD} supply $S_{ij}$ on the cut diagonals.
Together the denominators contain $\prod_{(ij)\in\mathcal D}S_{ij}$ for every tree.
Only $N_{\cT}[\rho]$ still refers to the tree.

\sub{Rewriting the numerator.}
The paths between consecutive leaves trace the tree boundary,
traversing each edge twice. Thus $\prod_f t_f^2=(-1)^{n-1}c_{12}c_{23}\cdots c_{n-1,n}c_{n1}$,
which does not refer to the tree. Canceling these adjacent
entries in Eq.~\eqref{newNtarget} and using $-(T_{ij}+U_{ij})=-2c_{ar}c_{bs}$ in the positive chart when
$S_{ij}=0$ gives the homogeneous relation
\begin{equation}
 N_{\cT}[\rho]=(-1)^{n(n-1)/2}\,\frac{(\bar R)^{d_n}}{(-2)^{d_n}}\,
 \frac{\prod_{(ij)\in\mathcal D\setminus\mathcal D_{\cT}}[-(T_{ij}+U_{ij})]}{\prod_{(ij)\in\mathcal D}\minor{j}{i}}
 \quad\text{on }\mathcal G_{\cT},
 \label{upfive}
\end{equation}
where the numerator ranges over uncut diagonals only. Since $\bar R=1$ in the positive
chart, we insert the power $(\bar R)^{d_n}$ that restores the $\GL(n)$ weight
$(n-3)(n-4)/2$ of $N_{\cT}[\rho]$.

\sub{One integrand.}
Inserting this in Eq.~\eqref{vpD}, the factors $-(T_{ij}+U_{ij})$ of the uncut
diagonals combine with those of the cut ones,
\begin{equation}
 \boxed{\displaystyle
 \mathcal I_{\cT}[\rho](C)\ \longrightarrow\
 (-1)^{n(n-1)/2}\,\frac{(\bar R)^{d_n}}{(-2)^{d_n}}
 \prod_{(ij)\in\mathcal D}\frac{-(T_{ij}+U_{ij})}{\minor{j}{i}S_{ij}}
 =(-1)^{n(n-1)/2}\,\mathcal I_\alpha(C).}
 \label{upsix}
\end{equation}
The two densities have the same simple poles on $\mathcal G_{\cT}$. They can differ away from it,
but their numerators agree there, which is all that enters the residue. The right-hand side no longer
refers to $\cT$. Hence the single function in Eq.~\eqref{unifiedOG} has the required residue
on every tree locus. Absorbing $s_{\cT}$ and $(-1)^{n(n-1)/2}$ in the
orientations, Eqs.~\eqref{newH} and~\eqref{omegatarget} give for every triangulation
\begin{equation}
 \boxed{\displaystyle
 \Res_{\mathcal G_{\cT}}
 \left(\mathcal I_\alpha\bigwedge_{a<b}\dd c_{ab}\right)
 =2^{n-2}\left(\prod_f t_f\right)
 \bigwedge_f\dd t_f
 \prod_{e\in E_{\rm int}}\mathcal K(t_e^2).}
 \label{poleresult}
\end{equation}
Thus at fixed signs $\boldsymbol\eta$,
\begin{equation}
 \int_{\Gamma_{\alpha,\cT,+,\boldsymbol\eta}}
 \dd\mu_{\rm OG}\,\delta^{2n}(C\Omega\Lambda)\,\mathcal I_\alpha(C)
 =\delta^3(\bP_{\rm tot})\prod_{e\in E_{\rm int}}
 \frac{\mathcal K(-w_e)}{2E_e}.
 \label{individualvalue}
\end{equation}
Here $\Gamma_{\alpha,\cT,+,\boldsymbol\eta}$ is the product of small circles around $S_{ij}=0$, one for each
uncut diagonal of $\cT$, at the solution of $C\Omega\Lambda=0$ with signs $\boldsymbol\eta$.
We orient it once for each tree, independently of $\boldsymbol\eta$, so that
Eq.~\eqref{individualvalue} holds with the sign shown.

Under $C\mapsto gC$ the weights of
$\dd\mu_{\rm OG}$,
$\delta^{2n}(C\Omega\Lambda)$ and $\mathcal I_\alpha$ in powers of $\det g$
are respectively $n-1$, $-2$ and $d_n-|\mathcal D|=3-n$.
Their product is invariant.

\cont{6. The two components and the signed contour}
The negative reference energy is implemented by the column exchange
$U_h:h\leftrightarrow\bar h$. It interchanges $\lambda_h$ and
$\tilde\lambda_h$, keeping $\bk_h$ fixed and reversing $e_h$.
Since $U_h\Omega U_h^t=\Omega$ and $U_h^2=1$,
$(CU_h)\Omega\Lambda=C\Omega(U_h\Lambda)$. This maps the two
components of $\OG(n,2n)$ into one another. On the second component
use the transported chart. Explicitly, for $C_-=C_+U_h$ define
\begin{equation}
 \mathcal I_\alpha^-(C_-)=\mathcal I_\alpha^+(C_-U_h),\qquad
 \Gamma_{\alpha,\cT,-,\boldsymbol\eta}(\Lambda)=
 \Gamma_{\alpha,\cT,+,\boldsymbol\eta}(U_h\Lambda)U_h .
 \label{transportmain}
\end{equation}
In particular $\bar R$ is evaluated on $C_-U_h$, where it is the minor of $C_-$
with column $\bar h$ replaced by $h$.
Each local contour $\Gamma_{\alpha,\cT,\kappa,\boldsymbol\eta}$ produces one
term in the sum over trees and signs. Taking $\Gamma_\alpha$ in Eq.~\eqref{OGansatz}
to be their weighted sum gives
\begin{equation}
 \frac12\sum_{\cT\ {\rm planar\ in}\ \alpha}
 \ \sum_{\kappa=\pm1,\ \boldsymbol\eta}
 \kappa M_{\cT}\int_{\Gamma_{\alpha,\cT,\kappa,\boldsymbol\eta}}
 \dd\mu_{\rm OG}\,\delta^{2n}(C\Omega\Lambda)\,\mathcal I_\alpha^{\kappa}(C)
 =8\,\delta^3(\bP_{\rm tot})\,I_n^\alpha\prod_ik_i .
 \label{contoursum}
\end{equation}
The common factor $1/2$ comes from the original triangle average.
The integer $\kappa M_{\cT}$ counts the signed choices of its marked
vertex. Equations~\eqref{individualvalue} and~\eqref{orderedtrace} give the result
for one cyclic order. Summing over $\alpha$ projects each internal edge onto even spins
as in Sec.~II.C and recovers the full correlator in Eq.~\eqref{polygon}.

\secstart{Cuts of Grassmannian residues at five and six points}\label{fivept}

\sub{The five-point double cut.}
Fix $\alpha=(12345)$ and consider the tree $12|3|45$ in
Fig.~\ref{fig:pentagon} with reference leg $h=3$. The central triangle has vertices
$q_1,q_3,q_4$. Its diagonals $e=(13)$ and $e'=(14)$ carry
$q_1-q_3=\bP_{12}$ and $q_4-q_1=\bP_{45}$, respectively.
Sections~\ref{localsew} and~\ref{local} give the pole conditions
$S_{24}=S_{25}=S_{35}=0$. At four points a
discontinuity in the internal energy localizes the integral on the pole $S_{24}=0$, where $c$, the measure
and the delta functions are glued from two three-point ones~\cite{CG}. Here the same gluing occurs on both
edges, and $c$ is built from three three-point path matrices with legs $(1,2,\bar e)$, $(e,3,e')$ and
$(4,5,\bar e')$ [Eq.~\eqref{pathglue}].

For a three-point path matrix with legs $(x,a,b)$ in cyclic order, $c_{xa}c_{xb}/c_{ab}=-t_x^2$. In this
chart it is, up to a sign, the three-point function of Ref.~\cite{CG} for scalars on $a,b$ and a spin-one
current on $x$ with the helicity supported on this component. Little-group covariance fixes three-point
functions up to normalization~\cite{CG}. At this helicity a spin-$J$ current therefore gives the $J$th
power, and two such currents with a scalar give the product of two powers.
At fixed order the expansion includes both even and odd $J$. Using
$\mathcal K(z)=\sum_{J\ge0}(2-\delta_{J0})z^J$ from Eq.~\eqref{uniqueKernel}, the kernels in
Eq.~\eqref{poleresult} become
\begin{equation}
 \mathcal K(t_e^2)\,\mathcal K(t_{e'}^2)
 =\sum_{J,J'\ge0}(2-\delta_{J0})(2-\delta_{J'0})\,
 \underbrace{\Bigl(\frac{c_{\bar e1}c_{\bar e2}}{c_{12}}\Bigr)^{\!J}}_{\langle\mathcal O\mathcal OJ\rangle}\,
 \underbrace{\Bigl(\frac{c_{e3}c_{ee'}}{c_{3e'}}\Bigr)^{\!J}
 \Bigl(\frac{c_{e'e}c_{e'3}}{c_{e3}}\Bigr)^{\!J'}}_{\langle J\mathcal OJ'\rangle}\,
 \underbrace{\Bigl(\frac{c_{\bar e'4}c_{\bar e'5}}{c_{45}}\Bigr)^{\!J'}}_{\langle J'\mathcal O\mathcal O\rangle},
 \label{fiveptglue}
\end{equation}
continued from $|t_e|,|t_{e'}|<1$. Restoring the parameter $t_{\bar e}$, set to one in
Eq.~\eqref{newgjmain}, only rescales $t_e$. As at four points~\cite{CG}, the measure in
Eq.~\eqref{poleresult} is the product of the three-point measures $\bigwedge\dd c^{(3)}$ divided by
$\dd t_{\bar e}/t_{\bar e}$ and $\dd t_{\bar e'}/t_{\bar e'}$. With Eq.~\eqref{fusionfactor} used on both
edges, the residue integrates to a weighted sum over $J,J'$ of products of three three-point integrals,
sewn by integrating over the spinors of $e$ and $e'$. The middle function is a product of one factor for
each current, as is the term of each solution $\sigma$ in Eq.~\eqref{eq:central-current-cut}.

The integral in Eq.~\eqref{individualvalue}, extended to $\kappa=-1$ by
Eq.~\eqref{transportmain}, depends on $P_{12}$ and $P_{45}$ only through $E_e=\eta_eP_{12}$ and
$E_{e'}=\eta_{e'}P_{45}$, and no other tree planar in $\alpha$ contains both edges. Acting with
$\Delta_{P_{12}}\Delta_{P_{45}}$ on Eq.~\eqref{contoursum} therefore keeps four times the part of
$\kappa M_{\cT}=\kappa\eta_e+\eta_e\eta_{e'}+\kappa\eta_{e'}$ odd in both signs. This is
$\eta_e\eta_{e'}$, the term of the middle vertex. Hence
\begin{equation}
 \sum_{\kappa,\eta_e,\eta_{e'}}\eta_e\eta_{e'}
 \int_{\Gamma_{\alpha,\cT,\kappa,\boldsymbol\eta}}\dd\mu_{\rm OG}\,\delta^{10}(C\Omega\Lambda)\,
 \mathcal I^\kappa_\alpha(C)
 =4\,\delta^3(\bP_{\rm tot})\Bigl(\prod_{i=1}^5k_i\Bigr)\Delta_{P_{12}}\Delta_{P_{45}}I_5^\alpha .
 \label{fiveptcut}
\end{equation}
The residues on the locus of this single tree, weighted by $\eta_e\eta_{e'}$, thus give the double cut in
$P_{12}$ and $P_{45}$ for this order. In Eq.~\eqref{orderedreduction} only the triangle
$\tau=\{12,3,45\}$ contains both diagonals. The additional flip in $k_3$ doubles its
contribution, so the double cut is half of $\Delta_\tau I_5^\alpha$. Summing
$\Delta_\tau I_5^\alpha$ over the four orders obtained by independently
reversing $12$ and $45$ projects both exchanges onto even spins.
It gives Eq.~\eqref{eq:cosmological-triple-cut} with
$\langle J\mathcal OJ'\rangle$ at the center.

\cont{The six-point star}
Now take $\alpha=(123456)$, $h=1$ and $\tau=\{A,B,C\}=\{12,34,56\}$ as in
Fig.~\ref{fig:star}. The central triangle has sides
\[
 q_1-q_3=\bP_{12},\qquad q_3-q_5=\bP_{34},\qquad q_5-q_1=\bP_{56}.
\]
This topology is sensitive to the choice of branch in scalar
sewing~\cite{BJ} and lies beyond the gluon half-ladder
formula of Ref.~\cite{YMGrass}.
The retained diagonals of the star are $(13),(35),(15)$, with signs
$\eta_A,\eta_B,\eta_C$. Equation~\eqref{polecondition} therefore specifies the six poles
$S_{14}=S_{24}=S_{25}=S_{26}=S_{36}=S_{46}=0$.
Now $c$ is built from four three-point path matrices, with legs $(i,j,\bar X)$ for each
arc $X=ij$ and $(A,B,C)$ at the center, and the kernels in Eq.~\eqref{poleresult} become
\begin{equation}
 \prod_{X\in\tau}\mathcal K(t_X^2)
 =\sum_{J_A,J_B,J_C\ge0}\,
 \underbrace{\Bigl(\frac{c_{AB}c_{AC}}{c_{BC}}\Bigr)^{\!J_A}
 \Bigl(\frac{c_{BC}c_{BA}}{c_{CA}}\Bigr)^{\!J_B}
 \Bigl(\frac{c_{CA}c_{CB}}{c_{AB}}\Bigr)^{\!J_C}}_{\langle J_AJ_BJ_C\rangle}\,
 \prod_{X\in\tau}(2-\delta_{J_X0})\,
 \underbrace{\Bigl(\frac{c_{\bar Xi}c_{\bar Xj}}{c_{ij}}\Bigr)^{\!J_X}}_{\langle\mathcal O\mathcal OJ_X\rangle},
 \label{sixptglue}
\end{equation}
continued from $|t_X|<1$. The central function is now a product of three factors, one for each current.

No other planar tree in this ordering contains all three channels.
Equation~\eqref{marks} gives
$\kappa M_\star=\eta_A+\kappa\eta_B+\kappa\eta_C+\kappa\eta_A\eta_B\eta_C$,
where only the term of the central vertex is odd in all three signs. Acting with
$\Delta_\tau$ on Eq.~\eqref{contoursum} therefore keeps eight times this term. Hence
\begin{equation}
 \boxed{\displaystyle
 \sum_{\kappa,\boldsymbol\eta}\kappa\eta_A\eta_B\eta_C
 \int_{\Gamma_{\alpha,\star,\kappa,\boldsymbol\eta}}
 \dd\mu_{\rm OG}\,\delta^{12}(C\Omega\Lambda)\,\mathcal I_\alpha^\kappa(C)
 =2\,\delta^3(\bP_{\rm tot})\Bigl(\prod_{i=1}^6 k_i\Bigr)\Delta_\tau I_6^\alpha .}
 \label{sixptcut}
\end{equation}
The eight orders obtained by independently reversing $12,34,56$ give
the two relative orientations on each of the three edges. Summing
$\Delta_\tau I_6^\alpha$ over these orders gives the even-spin cut
of Eq.~\eqref{eq:cosmological-triple-cut}, with
$\langle J_AJ_BJ_C\rangle$ at its center.

\end{document}